\documentclass{article}
\usepackage{arxiv}
\usepackage[T1]{fontenc}
\usepackage[utf8]{inputenc}
\usepackage{amsmath,amsthm}
\usepackage{newtxtext,newtxmath}
\usepackage{bm,graphicx,booktabs,microtype,xcolor}
\usepackage[font=small,labelfont=bf]{caption}
\usepackage[numbers,sort&compress]{natbib}
\usepackage[colorlinks=true,allcolors=blue!55!black]{hyperref}
\hypersetup{pdftitle={Universal law of double descent from a single eigenvalue},pdfauthor={Gilhan Kim}}
\newcommand{\doi}[1]{\href{https://doi.org/#1}{doi:\nolinkurl{#1}}}
\newcommand{\E}{\mathbb{E}}
\newcommand{\lR}{\lambda_{\mathrm R}}
\newcommand{\Tr}{\operatorname{Tr}}
\newcommand{\Hs}{\mathcal H}
\newcommand{\bw}{\bm w}
\newcommand{\bx}{\bm x}
\newcommand{\ph}{\bm\phi}
\newcommand{\df}{\mathrm{df}}
\newcommand{\dd}{\mathrm d}
\newcommand{\eq}[1]{Eq.~\eqref{#1}}
\newcommand{\eqs}[2]{Eqs.~\eqref{#1} and \eqref{#2}}
\newcommand{\panel}[1]{\textbf{#1}}
\newtheorem{proposition}{Proposition}

\title{Universal law of double descent from a single eigenvalue}
\date{}
\author{Gilhan Kim\\
Department of Electrical \& Computer Engineering\\
University of Southern California\\
Los Angeles, California, USA\\
\texttt{gilhan.kim@usc.edu}}
\renewcommand{\shorttitle}{Universal law of double descent from a single eigenvalue}

\begin{document}
\maketitle

\begin{abstract}
As a machine-learning model grows, its error on new data can fall, peak where the model just fits its training data, and fall again. Explanations of this double descent differ between models. Here we show that it follows from a single eigenvalue, the replicon, which measures the stability of replica symmetry in spin-glass theory. Its inverse amplifies the error and the response to replaced data. For vanishing regularization and independent features of equal variance the replicon equals the relative difference between the numbers of parameters and active constraints. It vanishes where they coincide, producing the peak, and grows again, producing the second descent. The peak is a jamming transition, where the model touches the boundary of replica symmetry breaking. The law unites least squares, support vector machines and logistic regression, with training samples as constraints, and maximum-likelihood learning, with system states. It extends to wide fully connected networks trained with small steps. It specifies when the second descent is absent. For correlated features it predicts further peaks, where the model again approaches this boundary, and the best size between peaks. From one trained model it predicts the stability of classifiers reading language models and their error at other sample sizes.
\end{abstract}


\section{Introduction}
\begin{figure}[t]
\centering\includegraphics[width=\textwidth]{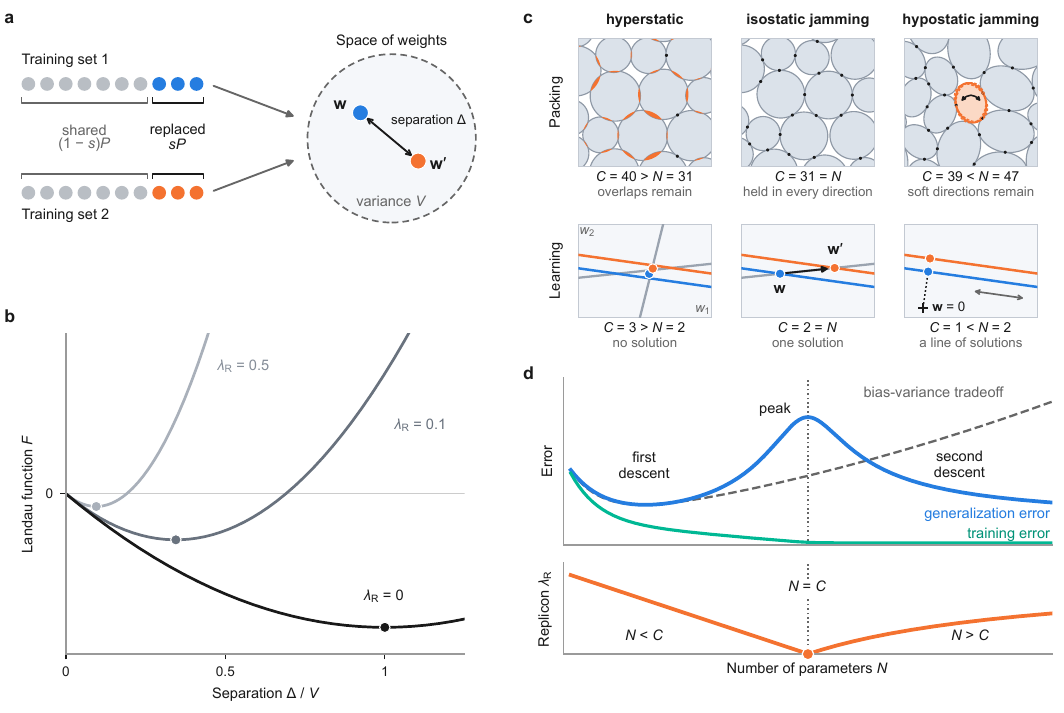}
\caption{\textbf{Double descent as a response of the trained model to its data.} \panel{a}, Two copies of a model, trained on data sets of $P$ samples that share all but a fraction $s$ of them, and the separation $\Delta$ between their weights. The dashed circle marks the variance $V$, the spread across independent training sets. \panel{b}, Landau function [\eq{eq:landau}] of the separation for the squared loss at $s=0.05$ and three values of the replicon $\lR$. Dots mark the minima. \panel{c}, Constraints in jamming and in learning. Top, simulated packings of 16 particles in a periodic box, where $C$ counts contacts and $N$ coordinates (Appendix~\ref{app:packings}). Compressed disks overlap (orange). At jamming, disks just touch (dots), and ellipses keep soft directions, in which no contact changes to first order, such as the rocking of the orange ellipse. Bottom, plane of $N=2$ weights for the squared loss without a ridge. On each line one sample is fitted exactly. Gray lines are shared, and one line is replaced (blue to orange, as in \panel{a}). The trained model (dots) has the smallest squared error for $C=3$, is the crossing point for $C=2$, and is the point closest to $\bw=0$ for $C=1$. It moves farthest for $N=C$. \panel{d}, Generalization error, training error and replicon versus the number of parameters $N$, shown schematically.}
\label{fig:concept}
\end{figure}

The quality of a machine-learning model is measured by its generalization error (GE), the error on new data. The GE has traditionally been explained by the bias-variance tradeoff~\cite{geman1992}, in which it is a U-shaped function of model size, because a small model cannot express the target and a large model fits the noise in its training data. In recent years many models have been found to behave differently~\cite{belkin2019,nakkiran2021}. Their GE first decreases, then rises to a peak at the size where the model can just fit its training data, and decreases again for larger models (Fig.~\ref{fig:concept}d), often to its lowest value. This behavior, called double descent, had appeared around 1990 in the statistical mechanics of linear networks~\cite{opper1990,krogh1992}.

Many recent studies computed the GE for linear regression, kernel methods, random features and several classifiers~\cite{hastie2022,mei2022,canatar2021,gerace2021,montanari2019}. The part of it that peaks is the variance, the spread of the trained model across training sets~\cite{rocks2022,adlam2020,dascoli2020}. Explanations of the peak and the second descent each rest on a different quantity, such as the smallest nonzero eigenvalue of the input correlations~\cite{advani2020}, an overfitting coefficient~\cite{canatar2021,simon2021}, a participation ratio of the kernel matrix~\cite{mel2021}, the rigidity~\cite{li2026} beyond a transition in the training dynamics~\cite{li2026,li2026b} or the distance to a jamming transition~\cite{spigler2019,geiger2020}. A common explanation has been missing. For unsupervised learning, in which a model learns the probability distribution of its data, some studies find double descent~\cite{george2026,urfin2026} and others do not~\cite{luzi2021,kim2023,kim2026}, and the conditions for it have not been settled.

The physics of disordered systems offers a quantity independent of the type of learning. Copies of a system that share the same disorder, here the training data, are called replicas. Their equivalence is replica symmetry, and its stability is measured by the replicon eigenvalue $\lR$~\cite{at1978}, which vanishes where replica symmetry breaking (RSB) sets in~\cite{mpv}. Gardner and Derrida computed the replicon for the perceptron~\cite{gardner1988,gardnerderrida1988}, which is also the simplest model of jamming, a transition described by the number of active constraints~\cite{franzparisi2016,franz2017}. Each quantity has been found to mark the threshold in particular cases~\cite{fontanari1993,vargahaszonits2016,canatar2025,raj2026,geiger2019}. The replicon has not been used to explain the second descent.

Here we show that double descent is one phenomenon for all convex losses, in supervised and unsupervised learning, and that one eigenvalue explains it, the replicon. The variance compares models trained on different data, so it is a response of the trained model to a change of its training data. This response, the replicon and the GE satisfy the law
\begin{align}
\Delta&=\frac{sV}{\lR}\qquad(s\to0),\label{eq:law}\\
\lR&=\frac{|N-C|}{\max(N,C)},\label{eq:count}\\
R&=\frac{S}{\lR}.\label{eq:ge}
\end{align}
Here $\Delta$ is the separation between two models whose training data differ in a small fraction $s$ (Fig.~\ref{fig:concept}a), $V$ the variance, $N$ the number of parameters, and $C$ the number of active constraints, those that act on the trained model. The source $S$ of the GE $R$ contains the noise in the data. Equation~\eqref{eq:count} holds for vanishing regularization and independent features of equal variance, and extends to any regularization and covariance [\eq{eq:dual}].

With growing model size the replicon falls to zero at $N=C$ and grows again, so the GE peaks and decreases. At the jamming transition $N=C$ the model touches the boundary of RSB without crossing it. For correlated features the law also predicts further peaks, where the model returns close to this boundary, and it gives a new criterion for the best model size between two peaks, the maximum of the replicon.

\section{Learning as a sum over constraints}
We study models with $N$ parameters $\bw$, trained by minimizing
\begin{equation}
U(\bw)=\sum_\mu\ell_\mu(h_\mu)+\frac\lambda2|\bw|^2,\qquad h_\mu=\bw\cdot\bm v_\mu ,
\label{eq:H}
\end{equation}
with convex functions $\ell_\mu$. Each term of the sum is a constraint, which acts on the weights with the force $-\ell_\mu'(h_\mu)$. We refer to $\lambda$ as the ridge and to the limit $\lambda\to0$ as ridgeless.

In supervised learning each of the $P$ training samples is a constraint. An input $\bx_\mu$ with the label $y_\mu=\pm1$ enters through $\bm v_\mu=y_\mu\bx_\mu$, and every $\ell_\mu$ is the squared loss $\frac12(1-h)^2$, the squared hinge loss $\frac12\max(1-h,0)^2$ used in support vector machines or the logistic loss $\ln(1+e^{-h})$.

For unsupervised learning we study maximum likelihood estimation (MLE) of a distribution $p_{\bw}(x)\propto\exp[\bw\cdot\ph(x)]$ with $N$ statistics $\ph(x)$ of the state $x$ of a system. The normalization of $p_{\bw}$ couples all states. When it is treated as an additional variable $\psi$, this coupling disappears (Appendix~\ref{app:learning}), and the negative log-likelihood takes the form of \eq{eq:H} with one constraint per state, $\bm v_x=\ph(x)$ and $\ell_x(h)=P\,e^{h-\psi}-n_xh$. The number $n_x$ of training samples in state $x$ plays the role of the label, and the force of a state is the observed minus the expected number of samples in it. Supervised and unsupervised learning thus pose the same problem (Table~\ref{tab:dict}).

The data contain a signal along one direction and noise. The GE is the mean loss $\ell$ on a new sample, up to a factor of 2 (Appendix~\ref{app:learning}), and for MLE the Kullback-Leibler divergence between the true and the learned distribution. The variance $V$ is the mean squared distance of the trained weights from their average over training sets. We derive the theory for independent Gaussian features of equal variance and large numbers of parameters and constraints. Its extension to any covariance also describes random features~\cite{mei2022,loureiro2022a}.

\begin{figure}[t]
\centering\includegraphics[width=\textwidth]{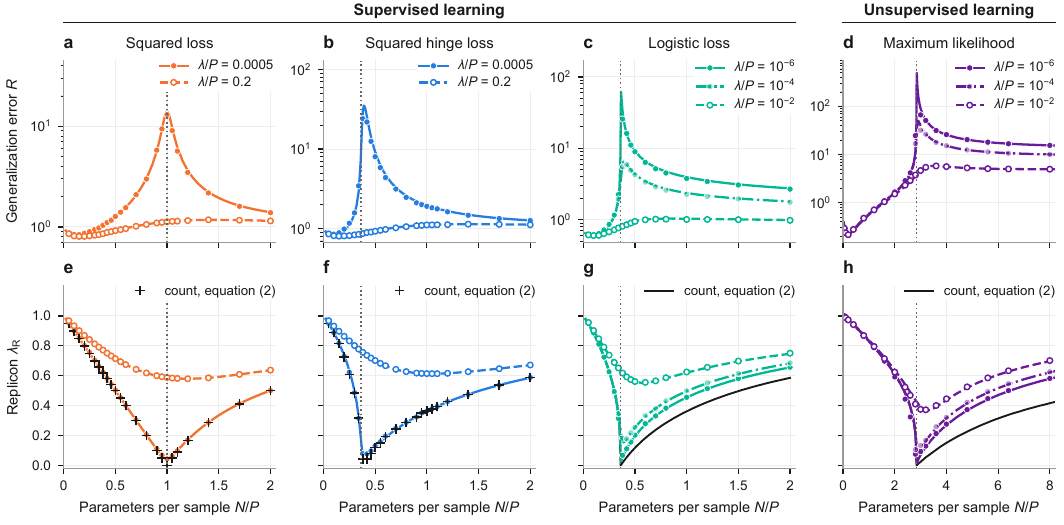}
\caption{\textbf{Generalization error and replicon in supervised and unsupervised learning.} \panel{a} to \panel{d}, GE versus the number of parameters per sample. \panel{e} to \panel{h}, Replicon obtained from the Hessian [\eq{eq:cos}]. Circles are medians over simulated data sets, and colored lines are the replica-symmetric theory with no fitted parameters. Black crosses in \panel{e},\panel{f} and black lines in \panel{g},\panel{h} give the count of active constraints [\eq{eq:count}], in \panel{e},\panel{f} from the active samples of the simulations at the smaller ridge $\lambda$ and in \panel{g},\panel{h} for vanishing ridge. Dotted lines mark the threshold $N^*$. Supervised learning uses $P=400$ samples and 32 data sets (24 for the logistic loss), and maximum likelihood uses $P=100$ samples of a system with 2,000 states and 48 data sets.}
\label{fig:ge}
\end{figure}

For a small ridge the GE shows double descent in all four problems (Fig.~\ref{fig:ge}, upper row). It peaks near the threshold $N^*$, the smallest size for which the model can satisfy every constraint. The threshold is $N^*=P$ for the squared loss, $0.362\,P$ for the squared hinge and the logistic loss, where the training set can be classified without error, and $2.85\,P$ for MLE, where the model can raise the probability of every sampled state relative to all others.

\begin{table}[t]
\caption{\textbf{Supervised and unsupervised learning as two instances of one problem.}}
\label{tab:dict}
\centering\small\renewcommand{\arraystretch}{1.2}
\begin{tabular*}{.86\textwidth}{@{\extracolsep{\fill}}lll@{}}
\toprule
 & \textbf{Supervised learning} & \textbf{Unsupervised learning (MLE)}\\
\midrule
Constraint & Sample $\mu$ & State $x$\\
Vector $\bm v$ & $y_\mu\bx_\mu$, input & $\ph(x)$, statistics\\
Data & Label $y_\mu$ & Number of samples $n_x$\\
Force $-\ell'$ & $-\ell'(h_\mu)$ & $n_x-P\,p_{\bw}(x)$\\
Curvature $\ell''$ & $\ell''(h_\mu)$ & $P\,p_{\bw}(x)$\\
Generalization error & Loss on new samples & $D_{\rm KL}(p_0\|p_{\bw})$\\
\bottomrule
\end{tabular*}
\end{table}

\section{Response to replaced training data}
Consider two copies of the model whose training sets share $(1-s)P$ samples and differ in the other $sP$. Their separation $\Delta=\frac12\,\E|\bw-\bw'|^2$ is zero for $s=0$ and equals the variance for $s=1$, when the two training sets are independent. In supervised learning the replica calculation yields a function of the separation whose minimum determines $\Delta$ (Appendix~\ref{app:response}),
\begin{equation}
F(\Delta)=\frac N{\chi^2}\Big\{\tfrac12\big[\lR+s(1-\lR)\big]\Delta^2-sV\Delta+\dots\Big\},
\label{eq:landau}
\end{equation}
where $\chi=\Tr\Hs^{-1}$ is the susceptibility of the trained model and $\Hs$ is the Hessian of $U$. This is a Landau function with the separation as the order parameter of RSB, the replaced data as a field $sV$, and the replicon as the coefficient of the restoring term (Fig.~\ref{fig:concept}b). Its minimum gives \eq{eq:law} for every convex loss. For the squared loss the omitted terms are zero, and
\begin{equation}
\frac\Delta V=\frac s{\lR+s(1-\lR)}
\label{eq:sqswap}
\end{equation}
holds for every $s$.

The replicon can be measured on one trained model as
\begin{equation}
\lR=\frac{[\Tr\Hs^{-1}]^2}{N\,\Tr\Hs^{-2}},
\label{eq:cos}
\end{equation}
which is positive and at most 1. In convex learning the replicon may thus approach zero but never changes sign. It is small when a few directions of low curvature dominate the response to a random force. Adding up the displacements caused by every changed force gives \eq{eq:law} without replicas, also for MLE with many states (Appendix~\ref{app:response}).

\begin{figure}[t]
\centering\includegraphics[width=\textwidth]{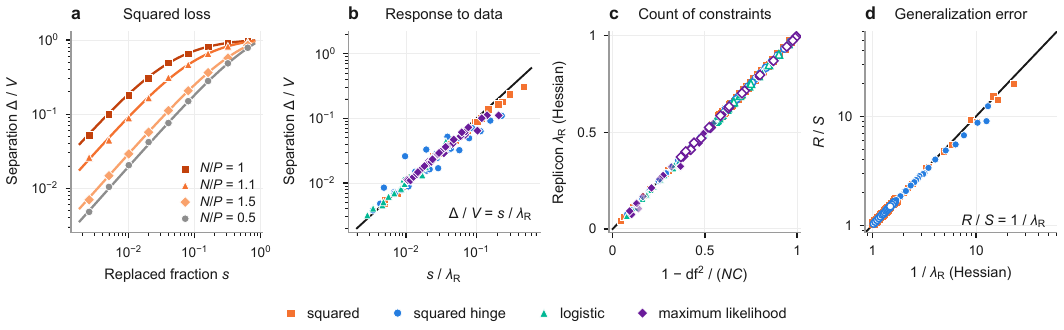}
\caption{\textbf{Test of the three relations of the law.} \panel{a}, Separation of two models after a fraction $s$ of the training samples has been replaced, for the squared loss at four sizes. Lines are \eq{eq:sqswap} with the replicon of the replica-symmetric theory. \panel{b}, Response at $s\le0.02$ for all four learning problems and all sizes. The line is \eq{eq:law}, with the replicon obtained from the Hessian. For MLE, $sV$ is replaced by the field of the replaced samples (Appendix~\ref{app:response}). Points below the line reflect higher orders in $s$, and the circles above it are from $N=0.3\,P$, where a few data sets dominate the average. \panel{c}, Replicon obtained from the Hessian versus the count of active constraints [\eq{eq:universal}] for every size and ridge of Fig.~\ref{fig:ge}. \panel{d}, Ratio of the GE to the source versus the inverse replicon for the squared and the squared hinge loss. The line is \eq{eq:ge}. In \panel{c},\panel{d}, open symbols belong to the largest ridge. Symbols are averages over 24 data sets in \panel{a},\panel{b} (medians over 16 for MLE) and medians over the data sets of Fig.~\ref{fig:ge} in \panel{c},\panel{d}.}
\label{fig:law}
\end{figure}

Simulations confirm these relations (Fig.~\ref{fig:law}a,b). For the squared loss at $\lambda=5\times10^{-4}P$, replacing 1\% of the samples separates the solutions by 18\% of the variance at $N=P$ and by 2\% at $N=P/2$. For all four problems the response to small $s$ follows \eq{eq:law} with the replicon from the Hessian, apart from corrections close to the threshold (Appendix~\ref{app:response}).

\section{Counting active constraints}
The loss enters the replicon solely through the numbers $\gamma_\mu=\chi\ell_\mu''/(1+\chi\ell_\mu'')$, which lie between 0 and 1. When $h_\mu$ is perturbed, training cancels the fraction $\gamma_\mu$ of the perturbation. A constraint with $\gamma_\mu=1$ holds $h_\mu$ fixed, and one with $\gamma_\mu=0$ does not respond. The number of active constraints $C$ and the effective degrees of freedom $\df$ are
\begin{equation}
C=\frac{\big(\sum_\mu\gamma_\mu\big)^2}{\sum_\mu\gamma_\mu^2},\qquad \df=\sum_\mu\gamma_\mu ,
\label{eq:C}
\end{equation}
and the replicon of any convex loss at any ridge is
\begin{equation}
\lR=1-\frac{\df^2}{N\,C}.
\label{eq:universal}
\end{equation}
For the squared loss $C$ is the number of samples, for the squared hinge loss the number of support vectors, and for the logistic loss and MLE, whose constraints are active to varying degrees, an effective number.

In the ridgeless limit the model cannot satisfy every constraint below the threshold, the data fix all parameters, and $\df=N$. Above the threshold every constraint can be satisfied, each $\gamma_\mu$ is 0 or 1, and $\df=C$. In both cases \eq{eq:universal} becomes \eq{eq:count}, and the replicon is zero at $N=C$. For the squared hinge loss and MLE a rigorous counterpart holds for any data set in general position, with at least $N+1$ constraints acting on the weights below the threshold and at most $N$ from the threshold on (Appendix~\ref{n:exact}).

With the parameters read as coordinates of particles and the active constraints as contacts, the trained model corresponds to a packing (Fig.~\ref{fig:concept}c). The threshold separates models that cannot satisfy every constraint from those that can, and is thus the jamming transition of the training problem. For a vanishing ridge the model at $N<C$ is hyperstatic, like a packing compressed beyond jamming, $N=C$ is isostatic jamming, as in packings of frictionless spheres~\cite{ohern2003}, and $N>C$ is hypostatic jamming, as in packings of ellipsoids, which keep soft directions~\cite{brito2018}. For $N=C$ the constraints just suffice to fix the weights. Among many constraints some combination is nearly dependent, which leaves one direction of the weights weakly held, and along it a small change of the data moves the model far. For $N<C$ the additional constraints hold this direction. For $N>C$, $N-C$ directions of the weights are free of constraints, and the displacement due to a new training sample spreads over many of them.

For small ridges the replicon almost vanishes at the threshold and rises (Fig.~\ref{fig:ge}, lower row). Across all problems, sizes and ridges the two sides of \eq{eq:universal} differ by 0.001 in the median and by at most 0.05 (Fig.~\ref{fig:law}c). The peak follows the threshold of individual data sets (Fig.~\ref{fig:single}) and appears in a Boltzmann machine of nine spins, with correlated and bounded statistics (Fig.~\ref{fig:cond}a).

\section{Generalization error and replicon}
For the squared and the squared hinge loss the GE is $R=S+cV$ (Appendix~\ref{app:source}). The source $S$ contains the noise and the part of the target that the model misses, and the fluctuations of the trained model contribute $cV$, with $c$ the fraction of active samples. The GE sets the magnitude of the forces during training, from which the fluctuations arise, and this yields $cV=(1-\lR)R$. Together they give \eq{eq:ge} at any ridge (Fig.~\ref{fig:law}d).

Without a ridge the GE diverges as $1/\lR$ for the squared loss, whose source is finite at $N=C$, and as $1/\lR^2$ for the squared hinge loss, whose source grows as $1/\lR$. For the logistic loss and MLE \eq{eq:ge} defines the source. It has no peak, since the GE just above the threshold is proportional to $\ln(1/\lambda)/\lR$ at small $\lambda$ (Appendix~\ref{n:exponents}). The peak thus originates in the minimum of the replicon in all four problems, and the loss sets its exponent.

Equations~\eqref{eq:law} and \eqref{eq:ge} combine to $R=S\Delta/(sV)$ for $s\to0$. A model near the peak generalizes poorly for the same reason it depends strongly on its training data.

\section{Conditions for double descent}
The part of the curve with $N<C$ is the U-shape of the bias-variance tradeoff. For noisy data a second descent follows if $N$ passes $C$ and the training has a finite solution beyond this point (Table~\ref{tab:cond}). Without a ridge the logistic loss and MLE have no finite solution for $N\ge N^*$, since their loss keeps decreasing as the weights are scaled up~\cite{candes2020,barndorff}. The GE then diverges, in MLE because all probability is concentrated on the sampled states (Appendix~\ref{n:exact}). Both therefore show the U-shape alone. A weak ridge bounds the weights, and both show double descent (Fig.~\ref{fig:ge}c,d).

\begin{figure}[t]
\centering\includegraphics[width=\textwidth]{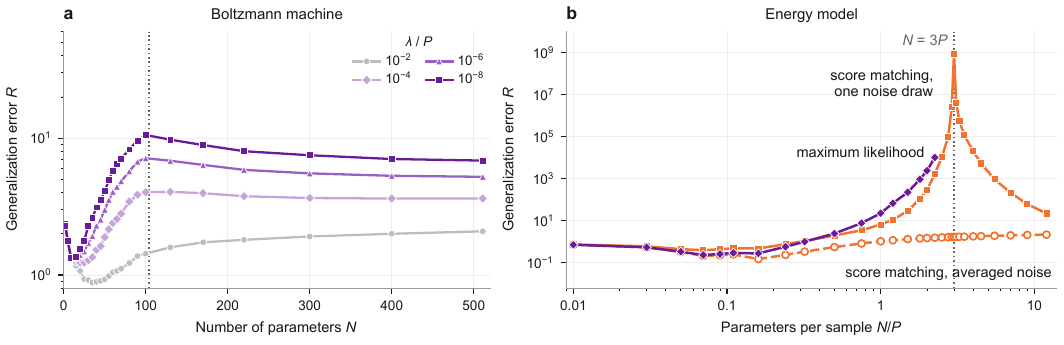}
\caption{\textbf{Double descent and U-shape in unsupervised learning.} \panel{a}, GE of a Boltzmann machine of nine spins, trained by maximum likelihood, versus the number of parameters for four ridges. The dotted line marks the median threshold $N^*=104$. Symbols are medians over 128 data sets with $P=50$ samples, eight for each of 16 targets. \panel{b}, GE of a single energy model trained in three different ways, without ridge, on the same $P=200$ samples in three dimensions. Compared with 0.73 for a model without parameters, it first falls to 0.39 (one noise draw), 0.15 (averaged noise) and 0.23 (MLE). With one noise draw per sample, score matching has $3P$ active constraints, and its GE peaks at $N=3P$ (dotted line), where the replicon drops to 0.002. With averaged noise the number of active constraints is unbounded, and the peak is absent. MLE is plotted up to $N=2.25\,P$, which is below its threshold. Symbols are medians over 48 data sets.}
\label{fig:cond}
\end{figure}

The count also applies to score matching~\cite{vincent2011}, which learns a distribution with a loss quadratic in the parameters. In three dimensions with one noise draw per sample there are $3P$ active constraints, and the GE of an energy model peaks at $N=3P$. With the noise averaged out the number of active constraints is unbounded, and the peak is absent (Fig.~\ref{fig:cond}b).

\begin{table}[t]
\caption{\textbf{Shape of the generalization error versus model size for noisy data.} Score matching is done with one noise draw per sample or with the noise averaged.}
\label{tab:cond}
\centering\small\renewcommand{\arraystretch}{1.2}
\begin{tabular*}{.86\textwidth}{@{\extracolsep{\fill}}lll@{}}
\toprule
\textbf{Loss} & \textbf{No ridge} & \textbf{Weak ridge}\\
\midrule
\multicolumn{3}{@{}l}{\textit{Supervised learning}}\\
Squared & Double descent & Double descent\\
Squared hinge & Double descent & Double descent\\
Logistic & U-shape & Double descent\\
\midrule
\multicolumn{3}{@{}l}{\textit{Unsupervised learning}}\\
Maximum likelihood & U-shape & Double descent\\
Score matching, one noise draw & Double descent & Double descent\\
Score matching, averaged noise & U-shape & U-shape\\
\bottomrule
\end{tabular*}
\end{table}

\section{Further peaks for correlated features}
\begin{figure}[t]
\centering\includegraphics[width=\textwidth]{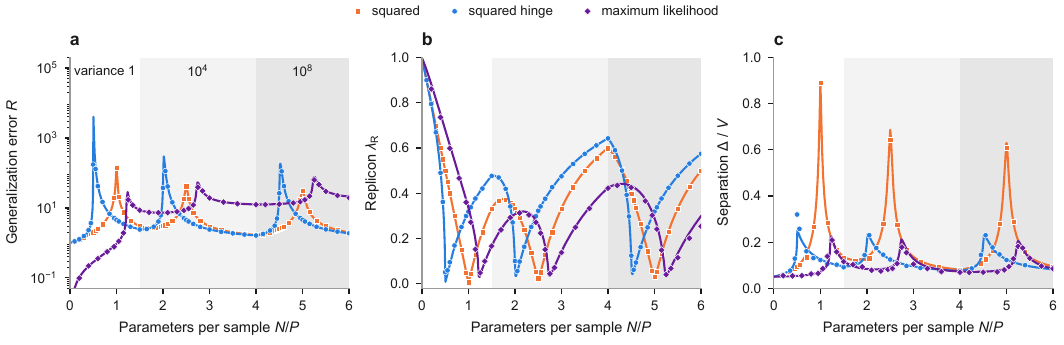}
\caption{\textbf{Multiple descent in supervised and unsupervised learning.} The data contain no signal, and the features form three groups with the variances 1, $10^4$ and $10^8$ and the sizes $1.5P$, $2.5P$ and $2P$, added in this order (shading). \panel{a}, GE. \panel{b}, Replicon. \panel{c}, Separation of two models after 5\% of the samples have been replaced. The peaks lie close to $N=C$, $C+1.5P$ and $C+4P$, with $C$ taken at the threshold, which equals $P$ for the squared loss, $P/2$ for the squared hinge loss and $1.22\,P$ for MLE. Symbols are medians over 96 data sets (48 for MLE) with $\lambda=10^{-5}P$, and with $P=400$ for random labels and $P=200$ for MLE of a uniform distribution on 400 states. Lines are the replica-symmetric theory with no fitted parameters. The two agree except close to the peaks of the squared hinge loss and MLE, where the threshold differs between data sets and the median GE is as low as 0.7 times the theoretical value.}
\label{fig:multi}
\end{figure}

Correlated features can produce several peaks, known as multiple descent~\cite{liang2020,adlam2020b,mel2021}. A principal component of variance $\sigma_i^2$ enters the replicon through $\tau_i=\sigma_i^2/(\sigma_i^2+\zeta)$, the fraction of its coefficient that the model learns on average, with $\zeta$ fixed by $\sum_i\tau_i=\df$. For any covariance, any ridge and any convex loss (Appendix~\ref{app:correlated})
\begin{equation}
\lR=1-\frac{\df^2}{N_{\rm e}\,C},\qquad N_{\rm e}=\frac{\big(\sum_i\tau_i\big)^2}{\sum_i\tau_i^2},
\label{eq:dual}
\end{equation}
which is symmetric under exchange of parameters and constraints. The replicon falls whenever the effective number of parameters $N_{\rm e}$ approaches $C$. For groups with widely separated variances, this happens when the strongest groups together have $C$ features and are isostatic on their own. Figure~\ref{fig:multi} displays three peaks for two supervised losses and MLE at the predicted sizes, where the response also peaks. Between two peaks the GE is lowest near the maximum of the replicon, so the law predicts these sizes as well. For the squared loss they follow from the training inputs without labels (Appendix~\ref{n:cov}).

\begin{figure}[t]
\centering\includegraphics[width=\textwidth]{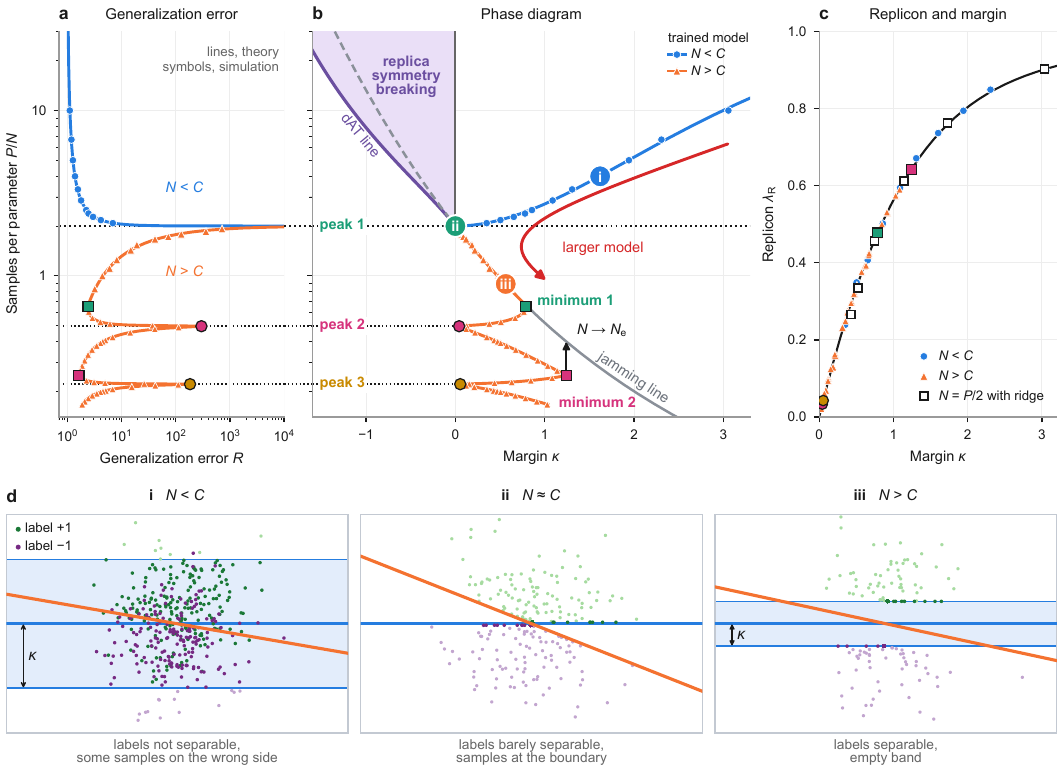}
\caption{\textbf{The peaks lie at the boundary of replica symmetry breaking.} Random labels and the ridgeless squared hinge loss. \panel{a}, GE and \panel{b}, phase diagram. The largest margin that all samples can reach defines the jamming line (gray, dashed for $\kappa<0$, where an upper bound is shown). For $N>C$ training yields the shortest weights that satisfy all constraints, which have the largest margin if all features have equal variance. The model with $\kappa=1/|\bw|$ then lies on this line, and otherwise below it. For $N<C$ most samples fall short of this $\kappa$. At $N=C$ (peak~1) the model touches the boundary of the RSB region (shaded). The colored path follows one model with growing $N$. It leaves the jamming line at $N=1.5P$, where the second of the three groups of Fig.~\ref{fig:multi} enters, and from there on $\kappa=(\bw^\top\Sigma\bw)^{-1/2}$ with the covariance $\Sigma$ (Appendix~\ref{n:cov}). Its squares mark the minima, the points of maximum stability. With $N_{\rm e}$ in place of $N$ (arrow) the path lies on the jamming line, and all peaks lie close to peak~1, at $\kappa\simeq0$ and $P/N_{\rm e}\simeq2$. \panel{c}, Replicon of the trained models versus their margin. White squares show $N=P/2$ with a ridge between $0.003\,P$ (left) and $P$ (right). In \panel{a} to \panel{c}, lines are theory (Appendix~\ref{app:diagram}), and symbols are medians over 8 data sets with $P=1,000$ (12 with a ridge, 96 with $P=400$ for the groups). \panel{d}, Decision boundary $\bw\cdot\bx=0$ of the trained models i to iii in \panel{b}, before (blue) and after (orange) 1\% of $P=400$ samples are replaced, in the plane of the two weight vectors. Here $N=100$, 208 (at peak~1) and 448, with $C=377$, 200 and 290 active samples. Dots are the shared samples, and active ones are dark. Each case is typical of 24 pairs of data sets (Appendix~\ref{app:simulations}).}
\label{fig:phase}
\end{figure}

\section{Contact with replica symmetry breaking}
The condition $\lR=0$ defines the de Almeida-Thouless (dAT) line of spin-glass theory, along which RSB sets in~\cite{at1978}. For random labels this line is known, since the ridgeless squared hinge loss is then equivalent to the perceptron with the margin $\kappa=1/|\bw|$~\cite{gardnerderrida1988,franzparisi2016}. Its replicon depends on $\kappa$ alone for any covariance and vanishes at $\kappa=0$ (Fig.~\ref{fig:phase}c). Replacing a few samples therefore turns the decision boundary farthest for $\kappa$ near zero (Fig.~\ref{fig:phase}d and Appendix~\ref{app:diagram}).

The RSB region lies at negative margins, and the margin of a trained model is never negative (Fig.~\ref{fig:phase}b). As $N$ increases, this margin decreases to zero, which is the rise to the peak. At $N=C$, where $\kappa=0$ and $P/N=2$, the model touches the boundary of the RSB region where the dAT line meets the jamming line. The second descent follows the jamming line at $\kappa>0$, where jamming is hypostatic~\cite{franzparisi2016}. This line marks the largest margin that all samples can reach, and the GE peaks where it changes sign (Fig.~\ref{fig:phase}a,b).

When stronger features enter, the margin falls close to zero at each further peak. Counted in $N_{\rm e}$, the model stays on the jamming line and returns close to the same isostatic point (Fig.~\ref{fig:phase}b).

At $\kappa=0$ two conditions hold together, and the GE diverges. The replicon is zero, so the linear response to replaced data diverges, and the weights, whose length is $1/\kappa$, become infinitely long, so the variance diverges as well. A ridge shortens the weights and widens the margin, and it acts on the replicon and the GE through the margin alone (Fig.~\ref{fig:phase}c and Appendix~\ref{app:diagram}). The model then stays away from the RSB region, and the peak is finite. With an optimal ridge it can disappear~\cite{nakkiran2021b} (Appendix~\ref{app:source}).

Double descent therefore arises because the trained model touches the boundary of RSB and moves away, and multiple descent because it comes back. Convexity allows this, since a convex space of solutions cannot split into clusters. For $\kappa>0$ the unit vectors $\bw$ that give every sample at least the margin $\kappa$ form one cluster, which shrinks to a point at the jamming line, where $C<N$. For $\kappa<0$ they split into many clusters inside the RSB region, and each shrinks to a point with $C=N$ (Fig.~\ref{fig:clusters}), where the replicon remains zero~\cite{franzparisi2016,franz2017}. The trained model stays outside this region at every size.

\begin{figure}[t]
\centering\includegraphics[width=\textwidth]{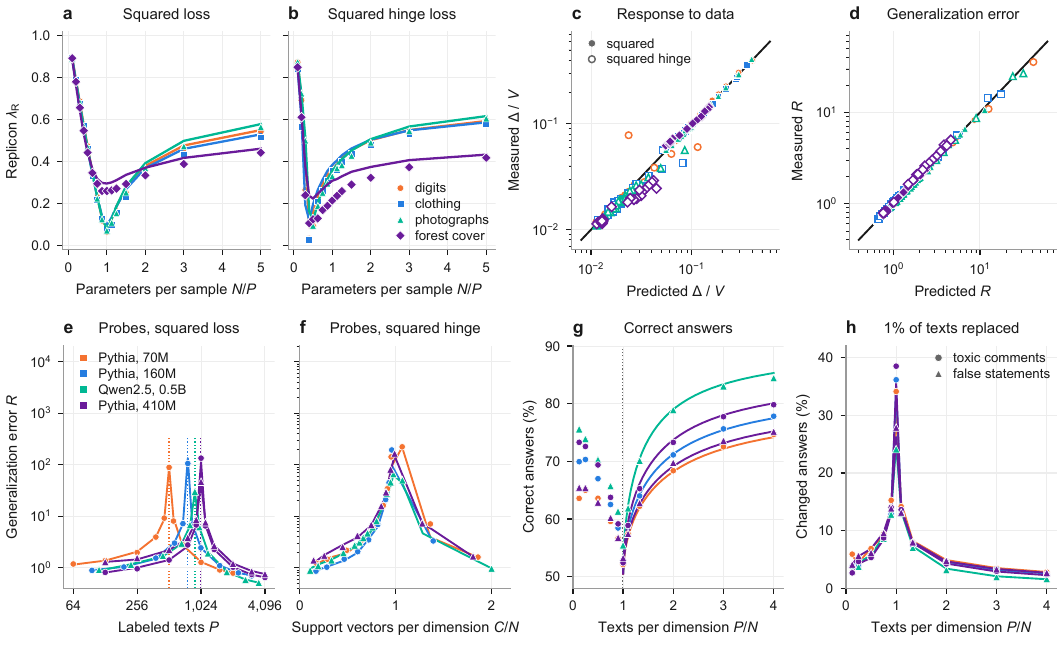}
\caption{\textbf{Prediction from one trained model on real data and for language models.} \panel{a} to \panel{d}, Random-feature models trained on four data sets. \panel{a},\panel{b}, Replicon at the ridge $\lambda=10^{-4}P$. Lines are the prediction [\eq{eq:onemodel}] from one trained model, averaged over 120 models, and symbols are the measurement $1-cV/R$ from independent models and test data. Two points of \panel{b} fall outside the range, $-0.30$ for clothing at $N=0.3\,P$ and $-0.08$ for photographs at $N=0.4\,P$. \panel{c}, Separation of two models after replacing 5\% (squared loss) or 1\% (squared hinge loss) of the samples, for every size and the ridges $10^{-4}P$ and $10^{-2}P$. The prediction is \eq{eq:sqswap} for the squared loss and \eq{eq:law} for the squared hinge loss. \panel{d}, GE measured on test data versus the leave-one-out prediction. Colors and markers in \panel{c},\panel{d} follow \panel{b}. Points are means over 24 repetitions with five independent training sets. \panel{e} to \panel{h}, Probes of four language models, trained with the squared hinge loss in \panel{f} and the squared loss otherwise, at $\lambda=10^{-6}P$. Symbols are measured, and lines are predictions from one probe (mean over 36). \panel{e}, GE versus the number of labeled texts. \panel{f}, GE versus the number of support vectors, with medians in place of means. Dotted lines mark $P=N$, and $C=N$ in \panel{f}. \panel{g}, Share of correct answers. Lines follow from one probe trained on $4N$ texts (mean over eight). \panel{h}, Share of answers changed by replacing 1\% of the training texts. Points are means over 12 repetitions with three independent training sets.}
\label{fig:predict}
\end{figure}

\section{Prediction on real data}
Equations~\eqref{eq:law} and \eqref{eq:sqswap} and the relation $cV=(1-\lR)R$ do not involve the distribution of the inputs, so they apply to real data. For the squared and the squared hinge loss, the kernel matrix of the training set gives in closed form how the prediction at a training input changes when that sample is removed, alone or together with a second sample. The single removal yields the standard leave-one-out estimate of the GE (Appendix~\ref{app:one}), and the double removal the mean squared displacement $d_\mu^2$ of the prediction at a new input caused by removing sample $\mu$. By \eq{eq:law} these displacements sum to $V/\lR$, and the replicon follows as
\begin{equation}
\lR=\Big[1+\frac{c}{R}\sum_\mu d_\mu^2\Big]^{-1}
\label{eq:onemodel}
\end{equation}
from one trained model, without test data.

We tested this prediction on four real data sets with random-feature models (Fig.~\ref{fig:predict}a to d). For the squared loss the predicted replicon agrees with $1-cV/R$ measured on independent models and test data to within 0.05 for all data sets, sizes and ridges, and the separation after replacing 5\% of the samples to within 13\%. The squared hinge loss shows larger deviations near the threshold at the smaller ridge (Appendix~\ref{app:real}). The theory replaces the effect of each sample by its typical value and breaks down when a few samples dominate (Appendix~\ref{n:sim}).

\section{Probes of language models}
Probes, linear classifiers trained on the activations of one layer, read out what a language model represents and detect misuse in deployed systems~\cite{kramar2026}. Their training is convex, with $N$ the width of the language model and $P$ the number of labeled texts, and has been analyzed for Gaussian data~\cite{njaradi2026,gao2026}. We trained probes on four language models to detect toxic comments or false statements (Fig.~\ref{fig:predict}e to h). For each model the GE peaks at $P=N$, where 52 to 56\% of the answers are correct, although an eighth of the texts yields 64 to 76\%. With the squared hinge loss the peak moves to between $P=3N$ and $5N$, where the number of support vectors equals $N$ (Figs.~\ref{fig:predict}f and \ref{fig:probes}a).

When a small fraction $s$ of the texts is replaced, the outputs for new texts shift with the variance $2\Delta$, and an answer changes if its output crosses zero. With \eq{eq:law} it follows that
\begin{equation}
\text{share of changed answers}\simeq2\varrho\,\sqrt{\frac{sV}{\pi\lR}},
\label{eq:flip}
\end{equation}
where $\varrho$ is the density of the outputs at zero. This share saturates near the peak. All quantities follow from one probe, which for 1\% of the texts predicts 25 to 36\% at $P=N$ and 2 to 3\% at $P=4N$, within 12\% of the measurement (Fig.~\ref{fig:predict}h). With Eqs.~\eqref{eq:count} and \eqref{eq:ge} one probe trained on $4N$ texts predicts the share of correct answers between $P=1.1N$ and $4N$, to within 2 percentage points (Fig.~\ref{fig:predict}g and Appendix~\ref{n:sim}).

\begin{figure}[t]
\centering\includegraphics[width=\textwidth]{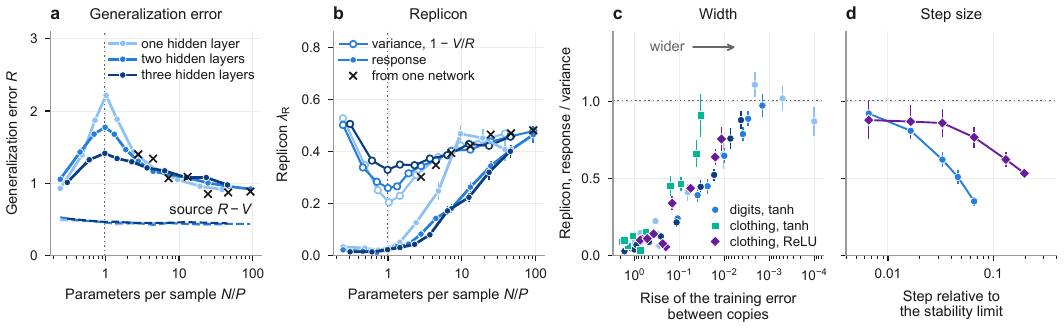}
\caption{\textbf{The response of fully connected networks reaches the law with growing width.} Classification of images into two classes with the squared loss and $P=200$ samples. All weights are trained, and copies start from the same initial weights. \panel{a},\panel{b}, Digits, even against odd. \panel{a}, GE (circles) and source $R-V$ (dashed lines). \panel{b}, Replicon obtained from the variance, $1-V/R$ (open circles), and from the response to replacing 5\% of the samples [\eq{eq:sqswap}] (filled circles). Crosses in \panel{a},\panel{b} are predictions from one trained network with two hidden layers [\eq{eq:onemodel}], averaged over 16 networks. For all networks of \panel{c} with $N\geq5P$ such predictions agree with $1-V/R$ to within 0.06 and with the GE to within about a third. \panel{c}, Ratio of the two values of the replicon in \panel{b} versus the largest rise of the training error on the straight line between the weights of two copies, whose training sets differ in 5\% of the samples (median). Circles have the colors of \panel{a}. The networks for images of clothing have two hidden layers with $\tanh$ or ReLU units. \panel{d}, The same ratio versus the training step relative to the stability limit at the start (Appendix~\ref{n:net}), for two hidden layers, $N\simeq46P$ and batches of five samples. In convex learning the ratio is 1 (dotted lines) and the training error does not rise. Symbols are means over 16 repetitions, except in \panel{a} to \panel{c} for digits at $N>45P$ (40) and in \panel{c} for clothing (10, at one size 9). Bars are standard errors.}
\label{fig:net}
\end{figure}

\section{Fully connected networks}
At infinite width deep networks become linear in their parameters~\cite{lee2020} and belong to convex learning. The law extends beyond convexity to wide fully connected networks with all weights trained, although those with two or three hidden layers are far from linear (Appendix~\ref{app:networks}). We trained networks with one to three hidden layers on images of digits or clothing by gradient descent with small steps (Fig.~\ref{fig:net}). The GE peaks at $N\simeq P$, and the second descent comes from the variance, as $R-V$ stays constant. With growing width the rise of the training error on the straight line between two copies disappears, as in a convex problem, and the response approaches \eq{eq:sqswap} for all depths and both data sets. For digits and $P=200$ the replicon from the response agrees with $1-V/R$ to within 13\% from $N\simeq10P$ on for one hidden layer and $N\simeq45P$ for more. Both lie near 0.45, below \eq{eq:count}, because network features are correlated. Appendix~\ref{n:net} covers departures in narrow networks and at larger steps and the dependence on $P$.

\section{Discussion}
A single law describes double descent in convex learning and extends to wide fully connected networks. The inverse of the replicon amplifies a model's GE and its sensitivity to the training data, and the replicon vanishes where the numbers of parameters and active constraints coincide. For correlated features the law also predicts further peaks and the best model size between them. The stability analysis of Gardner and Derrida and the constraint counting of jamming explain why and when double descent occurs. Among earlier quantities for linear regression, the participation ratio of Ref.~\cite{mel2021} and the rigidity of Ref.~\cite{li2026} equal the replicon, and the overfitting coefficient~\cite{canatar2021,simon2021} is its reciprocal.

For a ridgeless least-squares probe the least reliable number of labeled texts is the width of the language model, 4,096 to 16,384 for Llama~3~\cite{llama3}. Nonconvex problems whose solutions split into clusters require a theory with RSB.

\bibliographystyle{unsrtnat}
\bibliography{refs}

\appendix
\section{Methods}\label{app:methods}
\subsection{Learning problems}\label{app:learning}
In supervised learning the inputs are $\bx_\mu\sim\mathcal N(0,I_N)$. The label depends on the input along a single direction $\hat{\bm b}$, the teacher, and on variables the model has no access to, such as omitted features and label noise. In unsupervised learning, when $n_x$ of the $P$ training samples fall in state $x$, the negative log-likelihood equals $P\ln Z(\bw)-\sum_xn_x\,\bw\cdot\ph(x)$ with $Z(\bw)=\sum_xe^{\bw\cdot\ph(x)}$. The identity
\begin{equation}
\ln Z(\bw)=\min_\psi\Big[\psi-1+\sum_xe^{\bw\cdot\ph(x)-\psi}\Big],
\label{eq:logz}
\end{equation}
whose minimum lies at $\psi=\ln Z$, removes the coupling of the states. When $\psi$ is minimized jointly with $\bw$, the training objective takes the form of \eq{eq:H} up to a term independent of $\bw$. The curvature $\ell_x''$ of a state is the expected number of samples $P\,p_{\bw}(x)$. The logarithm of the true distribution $p_0(x)$ depends on the statistics of the model along one direction $\hat{\bm b}$ and on statistics outside the model, and the statistics are independent standard normal numbers. The theory involves only the projections $t_\mu=\hat{\bm b}\cdot\bm v_\mu$ and the distribution of the data at given $t_\mu$.

By symmetry the trained weights, averaged over training sets, equal $m\hat{\bm b}$, and the variance is $V=\E|\bw-\E\bw|^2$. For a constraint not used in training, $h$ takes the value of the cavity field
\begin{equation}
\omega=mt+\sqrt V z,\qquad z\sim\mathcal N(0,1).
\label{eq:omega}
\end{equation}
The GE is $R=\E[\ell'(\omega)^2]$ for the squared and the squared hinge loss, which is twice the mean loss, $R=\E[\ell(\omega)]$ for the logistic loss, and $R=D_{\rm KL}(p_0\|p_{\bw})$ for MLE, whose decomposition into bias and variance is known~\cite{heskes1998}. The use of the training loss matters, since the misclassification rate of a linear classifier is independent of $|\bw|$. It need not show the peak~\cite{montanari2019}, and for the logistic loss it can show double descent even without a ridge~\cite{deng2022}.

\subsection{Replica calculation}\label{app:replica}
We take $r$ copies $\bw_a$ at inverse temperature $\beta$, all trained on the same data. Once averaged over the data, their joint weight $e^{\mathcal A}$ depends on the projections $m_a=\bw_a\cdot\hat{\bm b}$ and on the overlaps $G_{ab}=\bw_a\cdot\bw_b-m_am_b$,
\begin{equation}
\mathcal A=\frac N2\ln\det G-\frac{\beta\lambda}2\sum_a(G_{aa}+m_a^2)+\sum_\mu\ln\E\prod_a e^{-\beta\ell_\mu(m_at_\mu+z_a)},\qquad z\sim\mathcal N(0,G).
\label{eq:action}
\end{equation}
The trained model follows from the limit $r\to0$ taken before $\beta\to\infty$. When all copies are equivalent, $G_{ab}=V+\delta_{ab}\chi/\beta$ and $m_a=m$. Including constraint $\mu$ in the training shifts $h_\mu$ from the cavity field to $h_\mu^*(\omega)=\arg\min_h[\ell_\mu(h)+(h-\omega)^2/(2\chi)]$ through the force $g_\mu(\omega)=(h_\mu^*-\omega)/\chi=-\ell_\mu'(h_\mu^*)$. The saddle-point equations are
\begin{equation}
V=\frac{\chi^2}N\sum_\mu\E[g_\mu^2],\qquad
\frac N\chi=\lambda+\sum_\mu\E\Big[\frac{\ell_\mu''}{1+\chi\ell_\mu''}\Big],\qquad
\lambda m=\sum_\mu\E[t_\mu g_\mu],
\label{eq:rs}
\end{equation}
with $\ell_\mu''$ evaluated at $h_\mu^*(\omega)$. In supervised learning with convex losses these equations have been proven~\cite{thrampoulidis2018,loureiro2022a}. A small difference between the copies, $G\to G+\delta G$ with $\delta G_{aa}=0$ and $\sum_b\delta G_{ab}=0$, changes the action by
\begin{equation}
\delta^2\mathcal A=-\frac{N\beta^2}{4\chi^2}\,\lR\,\Tr\delta G^2,\qquad \lR=1-\frac1N\sum_\mu\E[\gamma_\mu^2].
\label{eq:replicon}
\end{equation}
For the perceptron this is the known replicon eigenvalue~\cite{gardnerderrida1988,franz2017}, normalized so that $\lR=1$ in the absence of training data. With the definitions in \eq{eq:C}, where sums over $\mu$ include the average $\E$, it takes the form of \eq{eq:universal}, and the second saddle-point equation reads $\df=N-\lambda\chi$. Equation~\eqref{eq:cos} follows from the derivative of the same equation with respect to $\lambda$, and $\lR\le1$ is the Cauchy-Schwarz inequality. For MLE the sums run over the states, and the normalization $\psi$ of each copy is fixed by the action itself and leaves the equations unchanged. Appendices~\ref{n:symbols} and \ref{n:replicon} contain the symbols and the derivations.

\subsection{Response to replaced data}\label{app:response}
For two groups of copies, one trained on each data set, the action depends on the overlap $Q=V-\Delta$ between copies of different groups. Its stationary point obeys
\begin{equation}
\frac QV=\frac{\sum_\mu\E[g_\mu(\omega)\,\tilde g_\mu(\omega')]}{\sum_\mu\E[g_\mu^2]},
\label{eq:overlap}
\end{equation}
where $g_\mu$ and $\tilde g_\mu$ are the forces for the two data sets, the Gaussian parts of the cavity fields $\omega$ and $\omega'$ have covariance $Q$, and the sum in the numerator is over the shared samples in supervised learning and over all states in MLE. Expanding in $\Delta$ gives \eq{eq:landau} (Appendix~\ref{n:swap}). Equation~\eqref{eq:sqswap} is equivalent to a result for ensembles of linear networks~\cite{sollich1997}, and overlaps between models trained on partly shared data also enter the theory of resampling~\cite{koriyama2024}.

Without replicas, a change $\delta g_\mu$ of one force moves the weights by a random displacement of mean squared length $\E[\delta g_\mu^2]\Tr\Hs^{-2}$. These squared lengths add, and with \eq{eq:cos}
\begin{equation}
\Delta=\frac{\chi^2}{2N\lR}\sum_\mu\E[\delta g_\mu^2].
\label{eq:forces}
\end{equation}
In supervised learning, replacing $sP$ samples removes $sP$ forces and adds as many new ones, the sum equals $2sP\,\E[g^2]$, and \eq{eq:law} results. For a single sample this is a known cavity argument~\cite{wong2001}. In MLE each replaced sample changes $n_x$ by one in two states. Equation~\eqref{eq:law} then holds with the field $sV$ multiplied by a factor that tends to 1 as the number of states per sample grows. In the theory behind Fig.~\ref{fig:ge}d this factor is 0.95 at $N=0.2\,P$ and 0.65 at the threshold.

For the squared hinge loss, replacing samples also changes the set of active samples. The first omitted term of \eq{eq:landau} is positive and of order $\Delta^{5/2}$, and \eq{eq:law} needs $s\ll\lR^3$. At the threshold $\Delta/V\simeq\frac12(3\pi s)^{2/3}$ for random labels, so replacing 1\% of the samples yields $\Delta\approx0.1\,V$. Equation~\eqref{eq:overlap} gives the separation for every $s$ and matches the simulations to within about 15\% from $N=0.2\,P$ to $2P$, apart from $N=0.3\,P$, where three of the 24 data sets dominate the average.

\subsection{Generalization error and source}\label{app:source}
For the squared and the squared hinge loss a training sample is active if and only if $\ell'(\omega)\ne0$, which has the probability $c=C/P$. Integrating $\E[\ell'(\omega)^2]$ by parts over $z$ yields
\begin{equation}
R=S+c\,V,\qquad S=-\E[\ell'(\omega)\,(1-mt)].
\label{eq:loop2}
\end{equation}
For the squared loss this is the bias-variance decomposition, and $S$ is the GE of the model averaged over training sets. The force of an active sample is $g=-\ell'(\omega)/(1+\chi)$, and Eqs.~\eqref{eq:rs} and \eqref{eq:replicon} give $cV=(1-\lR)R$. For the squared loss the source is no smaller than the variance of the label noise, so for noisy data the GE diverges at $N=P$ without a ridge. At $N=C$ the GE stays finite if the replicon does not vanish, as for a finite ridge, where $\lR=2\sqrt{\lambda/P}$ for the squared loss at $N=P$ and small $\lambda$, or if the source vanishes along with the replicon, as for noiseless data that the model can represent.

Equation~\eqref{eq:ge} also explains why an optimal ridge can remove the peak~\cite{nakkiran2021b}. For the squared loss and isotropic features $\lR=1-\df^2/(NP)$, and the ridge can set $\df$ to any value between 0 and $\min(N,P)$. Let $S_0$ be the GE of a model without parameters, and let each feature lower the source by the same amount $S_1$ when it is learned completely. On average the model learns the fraction $\df/N$ of each coefficient, so the source is $S=S_0-S_1(2\df-\df^2/N)$. At fixed $\df$ the replicon grows with both $N$ and $P$, while $S$ decreases with $N$ and does not depend on $P$. The minimum of $S/\lR$ over all ridges therefore decreases with $N$ and with $P$.

\subsection{Correlated features}\label{app:correlated}
Let $\sigma_i^2$ be the eigenvalues of the covariance of the features, and measure distances between models in terms of the GE. The saddle-point equations then contain the sums $\chi=\sum_i\sigma_i^2/(\lambda+\Lambda\sigma_i^2)$ and $\chi_2=\sum_i[\sigma_i^2/(\lambda+\Lambda\sigma_i^2)]^2$ with $\Lambda=\sum_\mu\E[\gamma_\mu]/\chi$, and the replicon is $\lR=1-\chi_2\sum_\mu\E[\gamma_\mu^2]/\chi^2$. With $\zeta=\lambda/\Lambda$ one has $\Lambda\chi=\sum_i\tau_i=\df$ and $\Lambda^2\chi_2=\sum_i\tau_i^2$, which gives \eq{eq:dual}. Equations~\eqref{eq:law}, \eqref{eq:ge} and \eqref{eq:sqswap} keep their form (Appendix~\ref{n:cov}). For groups of features with widely separated variances, let $N_k$ be the number of features in the $k$ groups of largest variance, with $N_0=0$. For $N\ge C$ and $\lambda\to0$
\begin{equation}
\lR=\frac{(C-N_{k-1})(N_k-C)}{C\,(N_k-N_{k-1})},\qquad N_{k-1}\le C\le N_k ,
\label{eq:groups}
\end{equation}
which is zero each time $C$ equals one of the numbers $N_k$. The weaker features then act on the strongest $k$ groups as a small ridge.

\subsection{Phase diagram for random labels}\label{app:diagram}
The number of weight vectors of unit length that give each sample a margin of at least $\kappa$ follows from the replica-symmetric theory of the perceptron, whose dAT line reads~\cite{gardnerderrida1988,franzparisi2016}
\begin{equation}
\frac PN\,\E_z\big[f''(u)^2\big]=1,\qquad \frac PN\,\E_z\big[f'(u)^2\big]=\frac q{1-q},
\label{eq:dat}
\end{equation}
with $f(u)=\ln\Phi(-u)$, $u=(\kappa-\sqrt q\,z)/\sqrt{1-q}$, $\Phi$ the normal distribution function, $z$ a standard normal variable, and $q$ the overlap between two such vectors. The jamming line for $\kappa>0$ is given by $P/N=\alpha_{\rm J}(\kappa)$ with $1/\alpha_{\rm J}(\kappa)=(1+\kappa^2)\Phi(\kappa)+\kappa\Phi'(\kappa)$~\cite{gardner1988}. There $q\to1$, $-f''$ equals 1 for the active samples and 0 for the rest, and the dAT condition turns into $C=N$. The trained model has $C=\Phi(\kappa)P$ and
\begin{equation}
\lR=1-\alpha_{\rm J}(\kappa)\Phi(\kappa),\qquad R=\frac1{\kappa^2\alpha_{\rm J}(\kappa)}
\label{eq:random}
\end{equation}
on either side of the threshold $N^*=P/2$ and at any ridge. For $\kappa<0$, where the problem is nonconvex~\cite{annesi2023} and the dAT line comes before the jamming line~\cite{franzparisi2016,annesi2025}, the expression for $\lR$ would be negative, and $\alpha_{\rm J}(\kappa)$ is an upper bound on the jamming line~\cite{stojnic2013} (dashed in Fig.~\ref{fig:phase}b). Near $\kappa=0$ the variance is $V=1/\kappa^2$ and $R\simeq1/(2\kappa^2)$.

For given $N$ and $P$ each ridge corresponds to one margin,
\begin{equation}
\lambda=(1-\gamma)\Big[\frac N\gamma-\Phi(\kappa)P\Big],\qquad\gamma=\sqrt{\frac NP\,\alpha_{\rm J}(\kappa)},
\label{eq:ridge}
\end{equation}
where $\gamma$ is the common value of $\gamma_\mu$ for the active samples. In simulations with $P=2,000$, five sizes from $N=P/4$ to $P$ and four ridges from $10^{-3}P$ to $P$, the replicon follows \eq{eq:random} to within 0.013. The one exception is the smallest ridge at $N=P/2$, where it is lower by 0.03.

For random labels the angle $\theta$ between the weights of two data sets obeys $1-\cos\theta=\Delta/V$, so \eq{eq:law} gives the turn of the decision boundary in Fig.~\ref{fig:phase}d away from the threshold. The margin explains this turn for $N\ge N^*$. Every active sample then has $h_\mu=1$ in the ridgeless limit. Since $\lambda\bw=\sum_\mu g_\mu\bm v_\mu$ at the minimum of \eq{eq:H}, it follows that $\sum_\mu g_\mu=\lambda|\bw|^2$, and the mean of $\bm v_\mu$ weighted by the forces is $\kappa\bw/|\bw|$. The active samples thus act together as one sample at the distance $\kappa$ from the decision boundary. A sideways shift of their mean by $\kappa\tan\theta$ turns the boundary by the angle $\theta$, so the same shift turns it farther if $\kappa$ is smaller.

\begin{figure}[t]
\centering\includegraphics{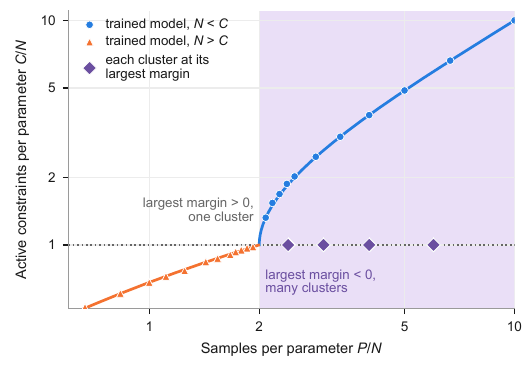}
\caption{\textbf{Active constraints per parameter for random labels.} The trained model (circles and triangles, simulations of Fig.~\ref{fig:phase}, lines, theory) passes through $C=N$ at $P/N=2$ and continues with $C<N$ where there is one cluster. Where there are many clusters, each of them has $C=N$ at its largest margin (diamonds, $N=40$, 192 searches in 16 data sets).}
\label{fig:clusters}
\end{figure}

\subsection{Clusters of solutions}\label{app:clusters}
The unit vectors $\bw$ that give every sample at least the margin $\kappa$ form a space of solutions that shrinks as $\kappa$ grows. Each cluster shrinks to a point, which is a local maximum of the smallest margin. There the active samples have the margin $\kappa$, and $\kappa\bw$ is an average of their vectors $\bm v_\mu$ with nonnegative coefficients. For data in general position $C\le N$. If $C<N$, there is a unit vector $\bm e$ orthogonal to all active samples and hence to $\bw$. Replacing $\bw$ by $(\bw+\epsilon\bm e)/\sqrt{1+\epsilon^2}$ divides the margin of every active sample by $\sqrt{1+\epsilon^2}$, which lowers a positive margin and raises a negative one. A cluster at $\kappa<0$ therefore shrinks to a point with exactly $C=N$. For $\kappa>0$ the solutions form a convex cone when their length is left free, so there is one cluster.

For Fig.~\ref{fig:clusters} we located the maxima for $N=40$ by sequences of linear programs from 12 random starting points in each of 16 data sets with a negative largest margin. The 192 searches ended in 2 to 12 different clusters per data set, all with $C=N$. The same holds for 264 searches in 22 data sets with $N=20$.

\subsection{Packings}\label{app:packings}
The packings in Fig.~\ref{fig:concept}c consist of 16 particles of two sizes with the ratio 1.4 in a periodic square box. Two overlapping particles have an energy equal to half the square of their overlap, defined as one minus the contact function of ellipses~\cite{perram1985}, which equals 1 at contact. Starting from random positions, the particles are shrunk in steps, and the energy is minimized at each step until the root-mean-square overlap falls below $10^{-6}$. The ellipses have the aspect ratio 1.35, and the compressed disks have radii 5.5\% above jamming. Each disk has two coordinates and each ellipse three. $N$ is their total number, reduced by the two uniform translations and increased by one for the particle size, which jamming fixes as well. This gives $N=31$ for the disks and 47 for the ellipses. The packing of ellipses has eight soft directions, and the one drawn is concentrated on a single ellipse.

\subsection{Vanishing ridge}\label{app:ridge}
For the logistic loss and MLE at $N\ge N^*$ and $\lambda\to0$ the weights equal $\ln(1/\lambda)\,\bw_N$, with $\bw_N$ the shortest vector that satisfies all constraints with a margin of 1. For the logistic loss $\bw_N$ is the ridgeless solution of the squared hinge loss~\cite{rosset2003}, and for MLE it assigns the same value of $\bw\cdot\ph$ to all sampled states and a value lower by at least 1 to every other state. The GE is finite at any small ridge and decreases past its peak, since the length of $\bw_N$ does not grow with $N$. The replicon approaches \eq{eq:count} with corrections of order $1/\ln(1/\lambda)$, which explains the distance between the curves and the black lines in Fig.~\ref{fig:ge}g,h (Appendices~\ref{n:exponents} and \ref{n:exact}).

\subsection{Simulations}\label{app:simulations}
For supervised learning in Figs.~\ref{fig:ge} and \ref{fig:law} the teacher has $6P$ features with weights $b_i\propto[1+15(i-1)/P]^{-1}$, $i=1,2,\dots$, normalized so that $|\bm b|=1$. The label is the sign of $\bm b\cdot\bx$, flipped with probability 0.1. The model uses the first $N$ features, and $P=400$. We minimize the squared loss by a linear solve and the other losses by Newton steps. The replicon is computed with \eq{eq:cos} from the Hessian restricted to directions orthogonal to $\bw$ and to the visible part of the teacher, which holds the overlaps fixed. The GE and the source follow from $m$ and $V$ of the trained model by integration over Gaussian test inputs. In Fig.~\ref{fig:law}a,b, $\lambda=5\times10^{-4}P$ for all three losses, and $sP=1,2,4,\dots,256$ samples are replaced from an independent pool, 8 times per data set for $sP\le8$ and 3 times otherwise. The replicon in Fig.~\ref{fig:law}b is the median over the data sets. In Fig.~\ref{fig:law}c the numbers $\gamma_\mu$ are evaluated on each trained model with $\chi$ from its Hessian for the logistic loss and MLE, and with $\chi$ from \eq{eq:rs} at the counted $C$ for the other two losses. In Fig.~\ref{fig:phase} the labels are random, and the ridge is lowered stepwise to $\lambda=10^{-6}P$ for equal variances and to $10^{-5}P$ for the groups. In panel \panel{d} the ridgeless solution is computed directly, and of 24 pairs of data sets the one with $1-\cos\theta$ closest to the mean is shown. The mean values correspond to $\theta=9.5^\circ$, $20.6^\circ$ and $12.1^\circ$.

For MLE in Figs.~\ref{fig:ge} and \ref{fig:law} each of the $20P$ states has independent standard normal statistics, and $\ln p_0$ is, up to a constant, a combination of $9.6P$ statistics with the same weights $b_i$, the first $N$ of which are used by the model. The likelihood with ridge is maximized by Newton steps, and the GE is obtained by summing over all states. In the theory $n_x$ follows a Poisson distribution with the mean $P\,p_0(x)$. More than 15\% away from $N^*$ the medians match the theory to within 7\% in the GE and 0.04 in the replicon, and for statistics $\pm1$ to within 13\% and 0.04. In Fig.~\ref{fig:law}b, $\lambda=10^{-4}P$, one or two samples are replaced, and each data set has four replacements.

In Fig.~\ref{fig:cond}b the target density on $[0,2\pi)^3$ is the exponential of five Fourier modes, smoothed by the Gaussian noise of score matching with the standard deviation 0.4. The $N$ statistics are $\cos(\bm k\cdot\bx)/|\bm k|$ and $\sin(\bm k\cdot\bx)/|\bm k|$, sorted by $|\bm k|$. The GE is the Fisher divergence to the target, half the mean squared difference between the scores. With one noise draw we take the solution of minimum norm beyond $N=3P$, and for MLE the likelihood of the noisy samples is maximized, with $Z$ evaluated on grids of $48^3$ to $192^3$ points.

\subsection{Prediction from one trained model}\label{app:one}
Let $K_{\mu\nu}=\bm v_\mu\cdot\bm v_\nu$ be the kernel matrix of the active samples, $\Gamma=(K+\lambda I)^{-1}$, and $\bm1$ the vector with all entries equal to 1. For the squared loss, the value of $h_\mu$ after removing sample $\mu$ is $\omega_\mu=1-(\Gamma\bm1)_\mu/\Gamma_{\mu\mu}$, and after removing $\mu$ and $\nu$ it is $\omega_\mu^{(\nu)}=1-[\Gamma_{\nu\nu}(\Gamma\bm1)_\mu-\Gamma_{\mu\nu}(\Gamma\bm1)_\nu]/(\Gamma_{\mu\mu}\Gamma_{\nu\nu}-\Gamma_{\mu\nu}^2)$. We set $R=\frac1P\sum_\mu(1-\omega_\mu)^2$, the leave-one-out estimate~\cite{rad2020}, and $d_\nu^2=\langle(\omega_\mu-\omega_\mu^{(\nu)})^2\rangle_{\mu\ne\nu}$. Replacing a sample amounts to one removal and one addition, so on average $d_\nu^2$ equals $\Delta$ at $s=1/P$. For the squared hinge loss we apply the same formulas at a fixed set of active samples, which is an approximation. An inactive sample contributes 0 to $R$ and has $d_\mu=0$, and removing an active sample $\nu$ lowers its $\omega_\mu$ by $(K\Gamma)_{\mu\nu}(\Gamma\bm1)_\nu/\Gamma_{\nu\nu}$, where $K_{\mu\rho}=\bm v_\mu\cdot\bm v_\rho$ for all active $\rho$. Appendix~\ref{n:sim} lists the steps as an algorithm.

\subsection{Real data}\label{app:real}
In Fig.~\ref{fig:predict}a to d each feature is $\sqrt{P/N}$ times the positive part of a linear function of the input, with Gaussian coefficients and constant of standard deviations 1 and 0.5. The inputs are centered and scaled to a mean squared norm of 1, after the columns of the table have been standardized. For real data $V$ and $\Delta$ are half the mean squared difference between the predictions of two models on test samples. Within a repetition all training sets share the same random features and 2,000 test samples, and training and replacement samples are drawn without overlap from 18,000 further samples. For the table we use the first 60,000 rows and the ten continuous columns. The classes are even versus odd class numbers for digits~\cite{lecun1998} and clothing~\cite{xiao2017}, vehicles versus animals for photographs~\cite{krizhevsky2009}, and the most frequent type versus all others for the table of forest cover types~\cite{blackard1999}. The models are trained on $P=400$ samples with 10\% flipped labels. For the squared hinge loss at $\lambda=10^{-4}P$ the predicted replicon is too high at almost all $N\ge0.3\,P$, by 0.02 to 0.08 in the median and by 0.14 to 0.49 at the largest deviation near the threshold. There the separation at $s=0.01$ is 0.5 to 3.3 times the predicted value, and away from the threshold it is frequently smaller, by up to one third, consistent with the term of order $\Delta^{5/2}$. The standard deviation of the prediction from a single model is typically 0.006 and 0.017 for the replicon and 12\% and 17\% for the GE, for the squared and the squared hinge loss.

\subsection{Probes of language models}\label{app:probes}
The models are Pythia with 70, 160 and 410 million parameters~\cite{biderman2023} and Qwen2.5 with 0.5 billion parameters~\cite{qwen2024}, of width 512, 768, 1,024 and 896. The texts are 19,488 comments, half of them toxic~\cite{borkan2019}, and 28,752 statements about the country of a city in the form of Ref.~\cite{marks2023}, about half of them false. Probes act on the standardized activations of the middle layer. The predictions in Fig.~\ref{fig:predict}g,h are derived in Appendix~\ref{n:sim}.

\subsection{Fully connected networks}\label{app:networks}
Figure~\ref{fig:net} uses the 1,797 test images of $8\times8$ pixels from Ref.~\cite{digits} and the first 2,400 test images of Ref.~\cite{xiao2017}, each reduced to their ten leading principal components. The two classes are the even and the odd class numbers, with 10\% flipped labels. The networks have hidden layers of equal width with $\tanh$ units, or with ReLU units for a second set of networks on clothing, and $N$ counts all weights and constants. The output at the initial weights is subtracted, so that training starts from zero. The squared loss is minimized without a ridge by 4,000 steps of gradient descent with momentum 0.9. The initial weights are Gaussian, with a variance inversely proportional to the number of inputs of a unit. The step size is one quarter of the inverse largest eigenvalue of $K=JJ^{\rm T}$ at the initial weights, where $J$ contains the derivatives of the outputs with respect to the weights, and four times as large for ReLU units. During training $J$ changes by 1.3 to 4 times its initial norm for two hidden layers and by 2.3 to 5.4 times for three, so even the widest of these networks are far from linear in their parameters. For one hidden layer the change decreases to a quarter of the initial norm at the largest width. Each repetition uses one set of initial weights, since different ones add to the variance~\cite{geiger2020,dascoli2020}, three independent training sets, and four further sets in which 5\% or 1\% of the samples are replaced. $R$, $V$ and $\Delta$ are evaluated on 590 other images, and the training error between two copies is evaluated on their shared samples. For the prediction from one network the formulas of Appendix~\ref{app:one} are applied to the kernel matrix $K$ at the trained weights.

\subsection{Statistics}\label{app:statistics}
No statistical tests were used. The legends state the number of independent data sets or repetitions behind each symbol and whether it is a mean or a median. Error bars in Fig.~\ref{fig:net} and the uncertainties in Appendix~\ref{n:net} are standard errors, obtained by resampling the repetitions.

\subsection{Use of AI tools}
The ideas, the physical picture and the first analytical and numerical results of this work are the author's own, date from 2023, and predate the use of AI tools. Claude Opus 5.6 (Anthropic) was used as an assisting tool for parts of the derivations and their verification, for the code and the numerical experiments, and for preparing the figures and the text. The author checked the results and takes full responsibility for the content.

\section{Symbols}\label{n:symbols}
Table~\ref{tab:symbols} lists the main symbols.
\begin{table}[h]
\caption{\textbf{Symbols.}}
\label{tab:symbols}
\centering\small\renewcommand{\arraystretch}{1.13}
\begin{tabular*}{\textwidth}{@{\extracolsep{\fill}}ll@{}}
\toprule
\textbf{Symbol} & \textbf{Meaning}\\
\midrule
$N$, $P$ & Number of parameters, number of training samples\\
$\E$ & Average over the data\\
$C$, $\df$ & Number of active constraints, effective degrees of freedom [\eq{eq:C}]\\
$N^*$ & Threshold, smallest $N$ for which the model can satisfy every constraint\\
$\bw$, $m$, $V$ & Weights, projection of the mean weights onto the teacher, variance of the weights\\
$\ell_\mu$, $h_\mu$, $\bm v_\mu$ & Loss of constraint $\mu$, its argument $h_\mu=\bw\cdot\bm v_\mu$, its vector\\
$U$, $\Hs$, $\lambda$ & Training objective, its Hessian, ridge\\
$\chi$ & Susceptibility $\Tr\Hs^{-1}$\\
$\omega$ & Cavity field, the value of $h$ for a constraint not used in training [\eq{eq:omega}]\\
$g_\mu$ & Force $-\ell_\mu'$ of constraint $\mu$ on the trained weights\\
$\gamma_\mu$ & Fraction of a change of $\omega$ that training cancels, $\chi\ell_\mu''/(1+\chi\ell_\mu'')$\\
$\lR$ & Replicon eigenvalue\\
$s$, $\Delta$, $Q$ & Fraction of replaced samples, separation of two models, their overlap $V-\Delta$\\
$R$, $S$, $c$ & Generalization error, source, fraction $C/P$ of active samples\\
$n_x$, $p_0$, $p_{\bw}$, $\psi$ & Number of samples in state $x$, true and learned distribution, $\ln Z$\\
$\sigma_i^2$, $\tau_i$ & Variance of principal component $i$, fraction of its coefficient that the model learns\\
$\zeta$, $N_{\rm e}$ & Scale $\lambda/\Lambda$, effective number of parameters\\
$\Lambda$, $\chi_2$ & Sums $\sum_\mu\E[\gamma_\mu]/\chi$ and $\sum_i[\sigma_i^2/(\lambda+\Lambda\sigma_i^2)]^2$ for correlated features\\
$K$, $\Gamma$ & Kernel matrix of the active samples, regularized inverse $(K+\lambda I)^{-1}$\\
$\kappa$ & Margin of unit weight vectors, $1/|\bw|$ for the trained model, $(\bw^\top\Sigma\bw)^{-1/2}$ for the covariance $\Sigma$\\
$\bar h$, $\sigma_h^2$, $\varrho$ & Mean and variance of $h$ on new texts, density of $h$ at zero\\
\bottomrule
\end{tabular*}
\end{table}

\section{Replicated action and replicon}\label{n:replicon}
\subsection{Saddle point}
For the replica-symmetric state we substitute $G_{ab}=V+\delta_{ab}\chi/\beta$ into \eq{eq:action} and retain the terms linear in $r$ and of leading order in $\beta$. With the Moreau envelope
\begin{equation}
M_\mu(\omega)=\min_h\Big[\ell_\mu(h)+\frac{(h-\omega)^2}{2\chi}\Big],
\label{eq:moreau}
\end{equation}
whose minimum lies at $h_\mu^*(\omega)$, one obtains $\mathcal A=-\beta r\,\bar U$, where $\bar U$ is the mean value of the training objective at its minimum,
\begin{equation}
\bar U=\sum_\mu\E M_\mu(\omega)+\frac\lambda2(V+m^2)-\frac{NV}{2\chi}.
\label{eq:Ubar}
\end{equation}
The envelope has the derivatives $M_\mu'=-g_\mu$, $\partial_\chi M_\mu=-g_\mu^2/2$ and $M_\mu''=\ell_\mu''/(1+\chi\ell_\mu'')=\gamma_\mu/\chi$. Stationarity with respect to $\chi$, $V$ and $m$ yields the three equations~\eqref{eq:rs}, where the second one makes use of $\partial_V\E M_\mu=\frac12\E M_\mu''$. Since $\dd h_\mu^*/\dd\omega=1-\gamma_\mu$, training cancels the fraction $\gamma_\mu$ of a change of the cavity field.

\subsection{Second variation}
We choose $\delta G$ with zero diagonal and zero row sums. On such matrices $G^{-1}$ acts as $\beta/\chi$, and the second-order term of the entropy $\frac N2\ln\det G$ is $-\frac N4(\beta/\chi)^2\Tr\delta G^2$. The ridge term is unchanged.

We expand the energy term using the identity $\E_{G+\delta G}=\E_G\exp(\frac12\sum_{ab}\delta G_{ab}\partial_a\partial_b)$ for Gaussian averages. It acts on a product over replicas, whose averages factorize for $r\to0$ at fixed $z$ and fixed data. Denote by $Y(\omega)$ the factor of a single replica. The second-order term involves $\sum\delta G_{ab}\delta G_{a'b'}$ with $a\ne b$ and $a'\ne b'$. Coinciding pairs $(ab)$ and $(a'b')$ contribute $2(Y''/Y)^2\Tr\delta G^2$, pairs sharing one index contribute $-4(Y'/Y)^2(Y''/Y)\Tr\delta G^2$ since the row sums are zero, and pairs with no shared index contribute $2(Y'/Y)^4\Tr\delta G^2$ since the total sum is zero. With the prefactor $\frac12\cdot\frac14$ these add up to $\frac14[(\ln Y)'']^2\Tr\delta G^2$, and $(\ln Y)''\to-\beta M_\mu''$ as $\beta\to\infty$. The first-order term is zero, so the energy contributes $+\frac14\beta^2\sum_\mu\E[(M_\mu'')^2]\Tr\delta G^2$. Adding both parts gives \eq{eq:replicon} with
\begin{equation}
\lR=1-\frac{\chi^2}N\sum_\mu\E\big[(M_\mu'')^2\big].
\label{eq:repM}
\end{equation}
A negative value would mean that copies trained on identical data end up in different minima.

\subsection{Maximum likelihood}
The weight of a copy contains the factor $Z^{-\beta P}$, which couples the states. This coupling is removed by the integral
\begin{equation}
Z^{-\beta P}\propto\int_{-\infty}^{\infty}\!\dd\psi\,\exp\Big\{-\beta P\Big[\psi+\sum_xe^{h_x-\psi}\Big]\Big\},
\label{eq:gamma}
\end{equation}
in which the states enter independently of each other with the loss $\ell_x(h)=P\,e^{h-\psi}-n_xh$. At large $P$ the integral is given by its saddle point $\sum_xp_{\bw}(x)=1$, which fixes $\psi$. Every equation above therefore holds with a sum over the states. Each copy carries its own $\psi$, yet the second variation acquires no extra term. By replica symmetry the mixed derivative of the action with respect to $G_{ab}$ and the $\psi$ of a given copy depends solely on whether that copy is one of the two copies $a$ and $b$. Its product with $\delta G_{ab}$ therefore sums to zero, because the row sums of $\delta G$ vanish.

\subsection{Replicon and Hessian}
At given values of $\ell''_\mu$, the second of Eqs.~\eqref{eq:rs} is the self-consistent equation for the resolvent trace $\chi=\Tr(\sum_\mu\ell''_\mu\bm v_\mu\bm v_\mu^\top+\lambda)^{-1}$. Differentiating with respect to $\lambda$ at fixed $\ell''_\mu$ gives $-(N/\chi^2)\chi'=1-\sum_\mu\E[(M_\mu'')^2]\chi'$, hence $\Tr\Hs^{-2}=-\chi'=\chi^2/(N\lR)$, which is \eq{eq:cos}. In MLE, $\Hs$ further contains a term of rank one from the mean of the statistics, which leaves the traces unchanged at leading order.

\section{Two data sets}\label{n:swap}
We take $r$ copies trained on each of the two data sets, with an overlap $Q=V-\Delta$ between copies of different groups, orthogonal to the teacher. Within each group the saddle point is the one of Appendix~\ref{n:replicon}, and $Q$ enters at order $r^2$. The determinant of the $2r\times2r$ overlap matrix contributes $-\frac N2r^2\beta^2Q^2/\chi^2$. Denote by $M_\mu$ and $\tilde M_\mu$ the envelopes of the constraint $\mu$ for the two data sets, by $g_\mu$ and $\tilde g_\mu$ the corresponding forces, and by $\omega$ and $\omega'$ its cavity fields in the two models, whose Gaussian parts have covariance $Q$. The constraint contributes $\ln\E\,e^{-\beta r[M_\mu(\omega)+\tilde M_\mu(\omega')]}$, whose $Q$-dependent part at this order equals $r^2\beta^2\E[M_\mu(\omega)\tilde M_\mu(\omega')]$. Therefore
\begin{equation}
\frac{\mathcal A_Q}{r^2\beta^2}=-\frac{NQ^2}{2\chi^2}+\sum_\mu\E[M_\mu(\omega)\tilde M_\mu(\omega')].
\label{eq:SQ}
\end{equation}
In supervised learning the sum is over the $(1-s)P$ shared samples, because a replaced sample enters the two groups with independent inputs and produces no term in $Q$. In MLE it is over all states, with different numbers of samples in the two data sets. For jointly Gaussian variables with fixed means and variances and covariance $Q$, Price's theorem yields $\partial_Q\E[M_\mu(\omega)\tilde M_\mu(\omega')]=\E[g_\mu(\omega)\tilde g_\mu(\omega')]$. Stationarity of \eq{eq:SQ} combined with the first of Eqs.~\eqref{eq:rs} yields \eq{eq:overlap}, with the sum in the denominator taken over all constraints of one data set.

\subsection{Landau function}
Up to a constant, $F(\Delta)=-\mathcal A_Q/(r^2\beta^2)$ at $Q=V-\Delta$. At $\Delta=0$ the two cavity fields coincide, and the first derivative equals $-NV/\chi^2+\sum_\mu\E[g_\mu\tilde g_\mu]=-\frac12\sum_\mu\E[\delta g_\mu^2]$, with $\delta g_\mu$ the change of the force. This is the field of \eq{eq:forces}. In supervised learning it equals $-sNV/\chi^2$, and the second derivative is
\begin{equation}
\frac N{\chi^2}-(1-s)P\,\E\big[(M'')^2\big]=\frac N{\chi^2}\big[1-(1-s)(1-\lR)\big],
\label{eq:second}
\end{equation}
giving \eq{eq:landau}. In MLE the second derivative is $(N/\chi^2)\lR$ for $s\to0$. For the squared loss $M_\mu$ is quadratic, the expansion stops, and \eq{eq:sqswap} holds for every $s$. In this case $\lR$ is, up to a factor of order one, the fraction of the data that has to be replaced before $\Delta$ is comparable to $V$. At $\lR=0$, replacing any finite fraction separates the models as much as an entirely new training set does.

\subsection{Squared hinge loss}
The second derivative $M_\mu''$ has a jump at $\omega=1$, and $\E[M_\mu''(\omega)M_\mu''(\omega')]$ depends on $\sqrt\Delta$ for small $\Delta$, so the first omitted term in \eq{eq:landau} is of order $\Delta^{5/2}$. It is as large as the quadratic term when $(\Delta/V)^{1/2}\sim\lR$, which means $s\sim\lR^3$. For random labels at the threshold $V$ diverges, the 1 in $\max(1-\omega,0)$ becomes negligible, and \eq{eq:overlap} turns into
\begin{equation}
\pi Q=(1-s)\Big[\sqrt{V^2-Q^2}+Q\,\Big(\pi-\arccos\frac QV\Big)\Big].
\label{eq:hingeQ}
\end{equation}
At $Q=V-\Delta$ the bracket equals $\pi Q+\frac{2\sqrt2}3V(\Delta/V)^{3/2}+\dots$, from which $\Delta/V\simeq\frac12(3\pi s)^{2/3}$ follows.

\section{Correlated features}\label{n:cov}
\subsection{Replicon for any covariance}
Let $\Sigma$, with eigenvalues $\sigma_i^2$, be the covariance of the features, and measure distances between models in terms of the GE, $|\bw|^2\to\bw^\top\Sigma\bw$. With $\Lambda=\sum_\mu\E[M_\mu'']$ and $\chi_2=\sum_i[\sigma_i^2/(\lambda+\Lambda\sigma_i^2)]^2$, the susceptibility is $\chi=\sum_i\sigma_i^2/(\lambda+\Lambda\sigma_i^2)$ and the variance is $V=\chi_2\sum_\mu\E[g_\mu^2]$. The replicon now reads
\begin{equation}
\lR=1-\chi_2\sum_\mu\E\big[(M_\mu'')^2\big].
\label{eq:repcov}
\end{equation}
Defining $\zeta=\lambda/\Lambda$ and $\tau_i=\sigma_i^2/(\sigma_i^2+\zeta)$, one has $\Lambda\chi=\sum_i\tau_i=\sum_\mu\E[\gamma_\mu]=\df$ and $\Lambda^2\chi_2=\sum_i\tau_i^2$, so the subtracted term equals $\sum_i\tau_i^2\sum_\mu\E[\gamma_\mu^2]/\df^2$, which is \eq{eq:dual}. The number $\tau_i$ is known as the learnability of a feature~\cite{simon2021}. It plays the same role for the parameters as $\gamma_\mu$ does for the constraints, and $\df$ exceeds neither $N_{\rm e}$ nor $C$. The response to a small change of $\Hs$ proportional to $\Sigma$ yields $\lR=\chi_2/\Tr(\Sigma\Hs^{-1}\Sigma\Hs^{-1})$, which takes the place of \eq{eq:cos}. The argument without replicas again gives \eq{eq:law}.

\subsection{Generalization error}
For the squared and the squared hinge loss $\Lambda=C/(1+\chi)$, and with $\df_2=\sum_i\tau_i^2$
\begin{equation}
\lR=1-\frac{\df_2}C,\qquad \lambda=\zeta\,(C-\df).
\label{eq:cov}
\end{equation}
Equations \eqref{eq:ge} and \eqref{eq:loop2} and the relation $cV=(1-\lR)R$ hold with $\E\bw\cdot\bm v$ in place of $mt$, because with $\Lambda^2\chi_2=\df_2=C(1-\lR)$ the variance equals $V=(P/C)(1-\lR)R$ and the integration by parts involves $V$ alone. The same is true of \eqs{eq:sqswap}{eq:overlap}, since $Q$ and $V$ carry the same factor $\chi_2$.

\subsection{Vanishing ridge}
For any convex loss and $\lambda\to0$, $\zeta$ goes to zero when $C>N$, so every $\tau_i$ goes to 1 and $\lR=1-N/C$ as before. When $C<N$, $\df=C$ and \eq{eq:dual} turns into
\begin{equation}
\lR=\frac1C\sum_i\tau_i(1-\tau_i),\qquad\sum_i\tau_i=C ,
\label{eq:pform}
\end{equation}
which is positive and goes to zero as $C\to N$. For groups with widely separated variances and $N_{k-1}<C<N_k$, $\zeta$ is of the order of the variance of group $k$. Then $\tau=1$ in the stronger groups, $\tau=0$ in the weaker groups and $\tau=(C-N_{k-1})/(N_k-N_{k-1})$ in group $k$, which gives \eq{eq:groups}. For the squared loss with groups of equal size the same factor enters a GE derived earlier~\cite{bodin2022}. At $C=N_k<N$ the minimum is finite and proportional to the square root of the ratio of the two variances. In Fig.~\ref{fig:multi}, \eq{eq:groups} matches the full theory to within 0.05 for the two supervised losses and, owing to the slow approach to the limit $\lambda\to0$, to within 0.12 for MLE.

\subsection{Condition for a further peak}
When a feature with the value $\tau$ is added to a ridgeless least-squares model with $N>P$, the constraint $\sum_i\tau_i=C$ shifts $\zeta$ by $\dd\ln\zeta=\tau/\sum_i\tau_i(1-\tau_i)$, and $\dd\tau_i=-\tau_i(1-\tau_i)\,\dd\ln\zeta$. Consequently $\sum_i\tau_i(1-\tau_i)$ changes by $\tau(1-\tau)-\tau(1-2\langle\tau\rangle)$, and
\begin{equation}
\frac{\dd\lR}{\dd N}=\frac\tau P\,(2\langle\tau\rangle-\tau),
\label{eq:further}
\end{equation}
with $\langle\tau\rangle$ the average of the $\tau_i$ weighted by $\tau_i(1-\tau_i)$. Hence the replicon decreases again if and only if the new feature is learned more than twice as well as the existing ones on average, $\tau>2\langle\tau\rangle$. When the features are added in order of decreasing variance, $\tau$ does not exceed any of the $\tau_i$, and the replicon grows for every $N>P$. Further peaks of this type therefore require strong features to come after weaker ones.

The further peaks are not associated with further dAT lines. According to \eq{eq:dual}, the replicon of a convex problem vanishes solely when all $\gamma_\mu$ and all $\tau_i$ are 0 or 1. With vanishing regularization this happens at $N=C$, and at $C=N_k$ in the limit of widely separated variances. At a further peak the model therefore approaches the instability without reaching it.

\subsection{Multiple descent in the phase diagram}
For random labels and the squared hinge loss at $\lambda\to0$, \eq{eq:random} remains valid for correlated features with the margin $\kappa=(\bw^\top\Sigma\bw)^{-1/2}$. For $C<N$ one has $\df=C=\Phi(\kappa)P$, and \eq{eq:dual} becomes $P/N_{\rm e}=\alpha_{\rm J}(\kappa)$. The model therefore stays on the jamming line for any covariance, with $N_{\rm e}$ in place of $N$. The line itself is the same for every covariance, because the outputs and $\bw^\top\Sigma\bw$ depend on the weights only through $\Sigma^{1/2}\bw$. Counted in $N$, the model lies below the line if the variances differ, since training minimizes $|\bw|$ and the largest margin requires the smallest $\bw^\top\Sigma\bw$. When strong features enter, $N_{\rm e}$ falls although $N$ grows, and the model returns along this line toward $\kappa=0$, where $N_{\rm e}=C$. Every further peak is thus an approach to the same isostatic point. Since $P/N$ falls steadily while $\kappa$ alternates, the path is a zigzag in the plane of $\kappa$ and $P/N$, with the peaks near $\kappa=0$ and the minima of the GE at the opposite turning points (Fig.~\ref{fig:phase}b). At the second and the third peak $\kappa$ is 0.042 and 0.054, and the replicon is 0.033 and 0.043. Replacing $N$ by $N_{\rm e}$ leaves $\kappa$ unchanged and moves each model vertically onto the jamming line (arrow in Fig.~\ref{fig:phase}b). Along this line the replicon grows and the GE falls with $\kappa$, so $\kappa$, $N_{\rm e}$ and the replicon are all largest at the minimum of the GE between two peaks. We call this minimum the point of maximum stability, since the margin is also known as the stability of a perceptron~\cite{opper1990}. At the two minima of Fig.~\ref{fig:phase}b $N_{\rm e}$ equals the sizes $1.5P$ and $2.5P$ of the groups completed there, so a larger group leads farther along the line. For the simulated models with $N>C$, where $N_{\rm e}$ is obtained from $C$ and the replicon, $P/N_{\rm e}$ lies within 3\% of the line, and the replicon beyond $N=1.5P$ follows \eq{eq:random} to within 0.011 (Fig.~\ref{fig:phase}c). For $N<C$ every $\tau_i$ is 1 and $N_{\rm e}=N$.

A different effective number of parameters was defined by the weights with which a prediction averages the training labels, and double descent folds back into a U-shape as a function of it~\cite{curth2023}. For the squared loss this number is proportional to the variance caused by label noise and is largest at the peak. The number $N_{\rm e}$ instead takes the value $C$ there, which locates the peak in advance.

\subsection{Measurement without the covariance}
For the squared and the squared hinge loss, let $\Gamma=(K+\lambda I)^{-1}$ be the inverse kernel matrix of the active samples, $K_{\mu\nu}=\bm v_\mu\cdot\bm v_\nu$. Then $\Tr\Gamma=1/\zeta$, \eq{eq:cov} gives $\Tr\Gamma^2=1/(\zeta^2C\lR)$, and hence $\lR=[\Tr\Gamma]^2/(C\,\Tr\Gamma^2)$. For the two supervised losses the symbols in Fig.~\ref{fig:multi}b were obtained in this way.

\subsection{Best size between two peaks}
By \eq{eq:ge} the GE is lowest near the maximum of the replicon if the source varies little. For random labels and the squared or the squared hinge loss the two sizes are equal, since the GE and the replicon depend on $\kappa$ alone. For the squared loss every sample is active, so the replicon follows from the inputs of the training set without labels. We simulated this loss for 40 problems with $P=200$ samples, two or three groups of features with random sizes and variances, and a signal in every group. Their GE has 50 minima that lie between two peaks at least 1.5 times higher. In all cases the size with the largest replicon, computed from the inputs of one training set, is within 9\% of the size with the lowest GE, and the GE at this size exceeds the minimum by at most 6\%. In the theory of this loss for 400 problems with signal-to-noise ratios (SNR) from 0.1 to 32, the source changes between two peaks by a factor of 1.1 in the median, and the replicon by a factor of 13. For the squared hinge loss with the groups of Fig.~\ref{fig:multi} the two sizes agree to within $0.05\,P$, with or without a signal. For MLE the largest replicon in Fig.~\ref{fig:multi}b lies at sizes 7\% and 12\% above those with the lowest GE.

Which of these minima is the lowest depends on the source, and thus on the groups that carry the signal. For features of equal variance and the squared loss without a ridge, the minimum beyond the peak is at $N/P=\sqrt{\rm SNR}/(\sqrt{\rm SNR}-1)$ if the SNR exceeds 1~\cite{hastie2022}, which is the size with $\lR=1/\sqrt{\rm SNR}$.

\section{Threshold and vanishing ridge}\label{n:exponents}
\subsection{Squared hinge loss}
We take the ridgeless limit at a fixed distribution of $t$ and introduce $\kappa=1/\sqrt V$, $\eta=m/\sqrt V$ and $\xi=\kappa-\eta t-z$, so that $1-\omega=\sqrt V\xi$. For random labels $m=0$ and $\kappa=1/|\bw|$. We write $\xi_+=\max(\xi,0)$. With $c=\Pr(\xi>0)=C/P$, $\rho_1=\E[\xi_+]$, $\rho_2=\E[\xi_+^2]$ and $\rho_t=\E[t\,\xi_+]$ the GE equals $R=\rho_2/\kappa^2$, and integrating by parts gives $\rho_2=\kappa\rho_1-\eta\rho_t+c$. In this limit \eq{eq:C} implies $\chi/(1+\chi)=N/C$ for $C>N$ and $\chi=(N-C)/\lambda$ for $C<N$, and the first and the third of Eqs.~\eqref{eq:rs} become
\begin{equation}
\begin{aligned}
C>N:&\quad N/P=c^2/\rho_2,\quad\rho_t=0,\\
C<N:&\quad N/P=\rho_2,\quad(N/P-c)\,\eta=\rho_t .
\end{aligned}
\label{eq:sides}
\end{equation}
At the threshold the weights diverge and $\kappa=0$. Both sets of equations then give $\rho_t=0$ and $N^*/P=\rho_2=c$, that is, $C=N$. For small $\kappa$ they give $\lR=\kappa\rho_1/\rho_2$ below and $\lR=\kappa\rho_1/[(1+\eta^2)\rho_2]$ above the threshold, so $\lR\propto\kappa$ and $R\simeq N^*/(P\kappa^2)\propto\lR^{-2}$. The source is of order $\sqrt V$ and accounts for one of the two powers, and for random labels $S\simeq1/(\pi\lR)$ and $R\simeq1/(\pi\lR^2)$.

The distance from the threshold follows from $\partial_\kappa\rho_2=2\rho_1$ and $\partial_\eta\rho_2=-2\rho_t=0$, so that $\rho_2=N^*/P+2\rho_1\kappa+O(\kappa^2)$. Above the threshold $(N-N^*)/P\simeq2\rho_1\kappa$. Below it $N/P=(\rho_2-\kappa\rho_1)^2/\rho_2=\rho_2-2\kappa\rho_1+O(\kappa^2)$, the linear terms cancel, and $N^*-N\propto\kappa^2$. The GE therefore diverges with the exponent 2 above and the exponent 1 below the threshold.

\subsection{Logistic loss and MLE}
For $\lambda\to0$ and $N\ge N^*$ the weights are $L\,\bw_N$ with $L=\ln(1/\lambda)$, and we set $\kappa=L/\sqrt V$. The forces are of order $\lambda L$ and $\chi$ is of order $1/\lambda$, so $\chi\ell_\mu''$ is at least of order $L$ for an active constraint and decays as a power of $\lambda$ for an inactive one. Each $\gamma_\mu$ therefore approaches 0 or 1 with corrections of order $1/L$, and \eq{eq:universal} yields $\lR=1-C/N$. The active constraints of the logistic loss are the support vectors of the squared hinge loss, so above the threshold $\lR\propto\kappa$ as before.

In MLE, training brings the cavity field $\omega=\sqrt V(\eta t+z)$ of every sampled state to a common value $\sqrt V\xi_0$ and that of every other state to at most $\sqrt V(\xi_0-\kappa)$. Writing $\xi=\xi_0-\eta t-z$ for the sampled states and $\xi=-\max(\eta t+z-\xi_0+\kappa,0)$ for all others, the force is $g=\sqrt V\xi/\chi$. Since $\sum_xp_{\bw}(x)=1$, the forces sum to zero, $\sum_x\E[\xi]=0$, and the first and the third of Eqs.~\eqref{eq:rs} become
\begin{equation}
\sum_x\E[\xi^2]=N,\qquad \sum_x\E[t\,\xi]=(N-C)\,\eta .
\label{eq:mlsides}
\end{equation}
Integrating the first equation by parts over $z$ shows that $(N-C)(1+\eta^2)$ equals $\kappa$ times the sum of $\E[\xi]$ over the sampled states. The threshold, where the weights diverge and $\kappa=0$, is therefore again the point $N=C$, and above it $\lR=1-C/N$ is proportional to $\kappa$. For both losses the GE is proportional to $\sqrt V=L/\kappa$ and near the threshold, where $\lR\propto\kappa$, to $L/\lR$. The source $S=\lR R$ divided by $L$ therefore stays finite at the threshold. For the data of Fig.~\ref{fig:ge} and $\lambda\to0$ it decreases from 0.152 at the threshold to 0.141 at $N=2P$ for the logistic loss, and it increases from 0.30 at the threshold to 0.58 at $N=9.6\,P$ for MLE. At the smallest ridge of Fig.~\ref{fig:ge} the source changes by less than one half beyond the peak, while the GE drops by more than a factor of 20. Solving Eqs.~\eqref{eq:rs} for MLE down to $\lambda=10^{-24}P$ and extrapolating in $1/L$ recovers $1-C/N$ to within 0.02 between $N=3.4\,P$ and $9.6\,P$.

\section{Rigorous statements at finite size}\label{n:exact}
\subsection{Squared hinge loss}
\begin{proposition}[Number of active samples]\label{p:index}
Suppose the distribution of the inputs has a density, the models use the first $N$ features, and $N^*$ is the smallest $N$ for which some $\bw$ satisfies $h_\mu>0$ for every $\mu$. Then $N^*\le P$, and the number $C$ of active samples of the ridgeless solution satisfies almost surely
\begin{equation}
C\ge N+1\quad(N<N^*),\qquad C\le N\quad(N\ge N^*).
\label{eq:index}
\end{equation}
\end{proposition}
\begin{proof}
With probability one, any $N$ or fewer of the vectors $\bm v_\mu$ are linearly independent. For $N\ge P$ the equations $\bw\cdot\bm v_\mu=1$ can be solved for every $\mu$, hence $N^*\le P$. Take $N<N^*$. In every direction some $\bm v_\mu$ has a negative projection, for otherwise a small rotation would give a positive projection to the at most $N-1$ vectors with zero projection. The loss therefore increases in every direction and attains a minimum, at which $\sum_\mu\max(1-h_\mu,0)\,\bm v_\mu=0$. Since the data are not separable, not every term vanishes, so the vectors of the active samples are linearly dependent and $C\ge N+1$. They span the whole space, which makes the minimum unique and equal to the limit $\lambda\to0$. Take $N\ge N^*$. The limit $\lambda\to0$ is the vector of minimum norm with $h_\mu\ge1$ for every $\mu$, and the active samples satisfy $\bw\cdot\bm v_\mu=1$. Any $N$ of these equations fix $\bw$, and almost surely no other sample satisfies its equation. Hence $C\le N$.
\end{proof}

\subsection{Generalization error after the threshold}
Padding a solution with zeros produces a vector with the same margins and the same norm, so for $N\ge N^*$ the norm of the ridgeless solution of the squared hinge loss does not grow with $N$. Let the test inputs be $\mathcal N(0,I_N)$, and let each label be flipped independently with probability $\varepsilon\in(0,\frac12]$. Conditional on the input, the margin of a test sample is $h=\pm|\bw\cdot\bx|$, and each sign has probability at least $\varepsilon$. For the squared hinge loss it follows that $\varepsilon\,|\bw|^2\le R\le(1+|\bw|)^2$, the upper bound being Minkowski's inequality. For the logistic loss $R\ge\E[\max(-h,0)]\ge\varepsilon\sqrt{2/\pi}\,|\bw|$, so $R\to\infty$ along any sequence of weights whose training loss goes to zero.

\subsection{Maximum likelihood}
\begin{proposition}[MLE]\label{p:abs}
Suppose the true distribution $p_0$ is positive on a finite set $\mathcal X$ of states, and the model of size $N$ contains the first $N$ of a sequence of statistics, $\ph_N$. (a) When the likelihood has no maximum in the model of size $N$, it has none in any larger model either, and the GE $D_{\rm KL}(p_0\|p_{\bw})$ goes to infinity along every sequence that maximizes the likelihood. (b) Let $\bw_N$ be the shortest vector for which $\bw_N\cdot\ph_N$ takes one common value on all sampled states and a value lower by at least 1 on all other states. If such a vector exists, the weights $\bw$ trained with a ridge satisfy $\bw/L\to\bw_N$ as $\lambda\to0$ with $L=\ln(1/\lambda)$, and $D_{\rm KL}/L\to\sum_xp_0(x)\,\bw_N\cdot[\ph_N(x')-\ph_N(x)]$, where $x'$ is any sampled state. (c) For almost all values of the statistics, $\bw_N$ exists whenever the likelihood has no maximum, and no more than $N$ constraints are active.
\end{proposition}
\begin{proof}
(a) A maximum exists if and only if the sample mean $\bar{\ph}_N$ lies in the relative interior of the convex hull of $\ph_N(\mathcal X)$~\cite{barndorff}. Otherwise there is a direction $\delta\bw$ along which $\delta\bw\cdot\ph_N$ is nonconstant on $\mathcal X$ and largest at every training sample. The vector $(\delta\bw,0,\dots,0)$ has this property in every larger model, so no maximum exists there either. A maximizing sequence converges to a distribution whose mean of $\delta\bw\cdot\ph_N$ equals the sample mean and thus the maximum. Its support is a proper subset of $\mathcal X$, and $D_{\rm KL}$ diverges because $p_0>0$ outside it. (b) The infimum of the loss without ridge equals the minimum of the loss of the model restricted to the sampled states. At the sum of $L\bw_N$ and a vector attaining this minimum, the loss without ridge lies $O(\lambda)$ above the infimum. As $\bw$ minimizes the loss with ridge, $|\bw|\le L|\bw_N|[1+o(1)]$, and its loss without ridge lies $O(\lambda L^2)$ above the infimum. Consequently $\bw\cdot\ph_N$ varies by $O(1)$ over the sampled states and is lower on all other states by at least $L[1-o(1)]$. Any limit of $\bw/L$ thus satisfies the constraints and is no longer than $\bw_N$, so it equals $\bw_N$. The GE follows from $-\ln p_{\bw}(x)$. (c) Almost surely the proper faces of the convex hull are simplices. When there is no maximum, the sampled states are therefore the vertices of the smallest face containing $\bar{\ph}_N$, and $\bw_N$ exists. Measured from one sampled state, the active constraints are linear equations for $\bw_N$, and almost surely no more than $N$ of them hold.
\end{proof}
The first part of \eq{eq:index} holds for MLE as well. At the maximum of the likelihood the forces $g_x=n_x-P\,p_{\bw}(x)$ satisfy $\sum_xg_x=0$ and $\sum_xg_x\,\ph_N(x)=0$. They are not all zero, because $p_{\bw}$ is positive on the states that were not sampled, and without such states there is no threshold. For almost all values of the statistics any $N+1$ of the vectors $(1,\ph_N(x))$ are linearly independent, so more than $N+1$ forces are nonzero.

\section{Further simulations and algorithm}\label{n:sim}
\subsection{First descent and finite ridge}
For the squared loss of Fig.~\ref{fig:ge}a the first descent stops at $N\simeq0.12\,P$ at a GE of 0.83, against 1 for a model with no parameters. For the squared hinge loss the smaller ridge moves the point $N=C$ from $0.362\,P$ to $0.40\,P$, and the maximum of the GE moves with it to $0.39\,P$.

\subsection{Thresholds of single data sets}
\begin{figure}[!ht]
\centering\includegraphics[width=\textwidth]{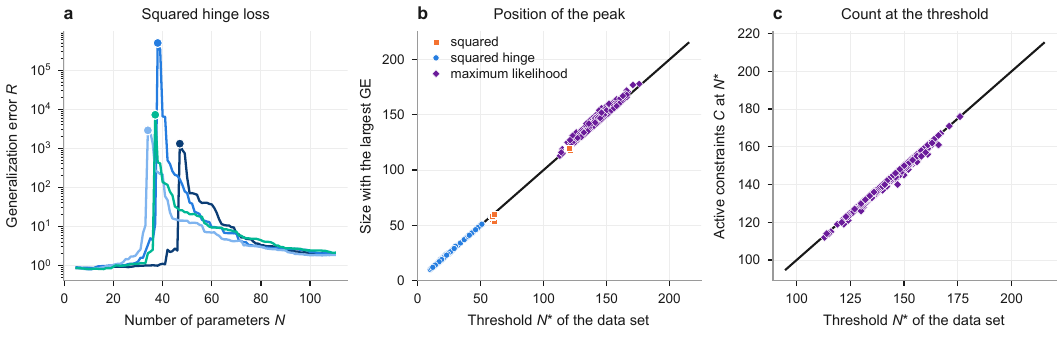}
\caption{\textbf{Peak and threshold of single data sets.} \panel{a}, GE of the squared hinge loss without ridge for four data sets of $P=120$ samples. Dots mark the threshold $N^*$ of each data set, at which its samples become separable. \panel{b}, Size with the largest GE versus the threshold for 124 data sets of the squared and the squared hinge loss without ridge ($P=60$ and 120, $N^*=P$ for the squared loss) and 384 data sets of MLE with the ridge $10^{-4}P$ ($P=50$). \panel{c}, Number of active constraints at the threshold versus the threshold for the same 384 data sets. Lines are the diagonals. The horizontal positions of the squares are spread by about one parameter for visibility.}
\label{fig:single}
\end{figure}

The peak tracks the threshold of individual data sets (Fig.~\ref{fig:single}). In 124 data sets of $P=60$ or 120 samples without ridge, the GE peaks within one parameter of the threshold of the same data set, in every case for the squared hinge loss and in about 90\% of cases for the squared loss. For MLE with $P=50$ samples on 1,000 states, the number $C$ at $N^*$ is within 3 of $N$ for 98\% of 384 data sets, and with the ridge $10^{-4}P$ the GE of each data set peaks 0 to 10 parameters above its own $N^*$. These are 24 data sets for each of 16 realizations of the statistics, and $\bw_N$ is obtained by nonnegative least squares.

\subsection{Boltzmann machine}
The statistics of a Boltzmann machine are correlated and bounded, which puts them outside the assumptions of the theory. We trained a machine of nine spins with interactions of all orders by maximum likelihood on $P=50$ samples. Its statistics are the 511 products of the spins, sorted by the number of factors, and the target weights are normally distributed with a standard deviation that is $\frac12$ for single spins and is halved with each further factor. The GE peaks near the threshold and decreases beyond it for a weak ridge (Fig.~\ref{fig:cond}a). At $\lambda=10^{-8}P$ the median GE is 1.3, 10.5 and 6.9 at $N=9$, 100 and 511, and the median threshold is $N^*=104$. The number of active constraints at the threshold is $C\simeq0.8\,N$.

\subsection{Energy model}
In Fig.~\ref{fig:cond}b the GE of score matching with one noise draw falls by more than seven orders of magnitude from the peak to $N=12\,P$. The maximum of the likelihood exists for all 48 data sets at the sizes shown, and at larger sizes the density of some data sets becomes too narrow for the grid.

\subsection{Real data}
From the replicon and the GE of one model also follows the GE of the average of five models trained on independent data sets, $[\lR+(1-\lR)/5]\,R$. For the squared loss the measured GE of this average is 0.90 to 1.04 times the predicted value. For the squared hinge loss at $\lambda=10^{-2}P$ the predicted replicon agrees with the measured one to within 0.03. On the same data the participation ratio of Ref.~\cite{mel2021}, which equals the replicon of the squared loss for Gaussian features, differs from the measured replicon by up to 0.20 for $N>P$.

The theory breaks down when a few samples dominate. For the table of forest cover types this occurs when its 44 binary columns, most of them rarely nonzero, are included. Then 1\% of the samples account for 31\% of the squared norm of the inputs, and the replicon predicted at $N=P$ is 0.26, while $1-V/R$ is 0.05.

\subsection{Algorithm}
The replicon, the GE and the variance follow from one trained model and its training set in five steps, for the squared loss or, at a fixed set of active samples, for the squared hinge loss.

\noindent\begin{minipage}{\textwidth}
\noindent\rule{\textwidth}{.6pt}
\noindent\textbf{Input} \ training inputs or features $\bx_\mu$ with labels $y_\mu=\pm1$, $\mu=1,\dots,P$, ridge $\lambda$, trained weights $\bw$\\
\textbf{Output} \ replicon $\lR$, GE $R$, variance $V$, separation $\Delta$ after replacing a fraction $s$ of the samples
\begin{enumerate}\setlength{\itemsep}{1pt}
\item Set $\bm v_\mu=y_\mu\bx_\mu$. All samples are active for the squared loss, and those with $\bw\cdot\bm v_\mu<1$ for the squared hinge loss. Let $C$ be their number and $c=C/P$.
\item Compute $K_{\mu\nu}=\bm v_\mu\cdot\bm v_\nu$ for the active samples and $\Gamma=(K+\lambda I)^{-1}$.
\item Remove one sample. For each active $\mu$ the output becomes $\omega_\mu=1-(\Gamma\bm1)_\mu/\Gamma_{\mu\mu}$. Set $R=\frac1P\sum_\mu(1-\omega_\mu)^2$, summed over the active samples.
\item Remove a second sample $\nu$, which is active. The output for every sample $\mu\ne\nu$ falls by
\[
\omega_\mu-\omega_\mu^{(\nu)}=\begin{cases}\dfrac{\Gamma_{\nu\nu}(\Gamma\bm1)_\mu-\Gamma_{\mu\nu}(\Gamma\bm1)_\nu}{\Gamma_{\mu\mu}\Gamma_{\nu\nu}-\Gamma_{\mu\nu}^2}-\dfrac{(\Gamma\bm1)_\mu}{\Gamma_{\mu\mu}}&(\mu\ \text{active}),\\[12pt]
\dfrac{(\Gamma\bm1)_\nu}{\Gamma_{\nu\nu}}\displaystyle\sum_{\rho}\bm v_\mu\cdot\bm v_\rho\,\Gamma_{\rho\nu}&(\mu\ \text{inactive}),\end{cases}
\]
where $\rho$ runs over the active samples. Set $d_\nu^2=\frac1{P-1}\sum_{\mu\ne\nu}\big(\omega_\mu-\omega_\mu^{(\nu)}\big)^2$.
\item Return $\lR=\big[1+\frac cR\sum_\nu d_\nu^2\big]^{-1}$, $V=(1-\lR)R/c$, and $\Delta=sV/\lR$ for small $s$.
\end{enumerate}
\noindent\rule{\textwidth}{.6pt}
\end{minipage}

\medskip
\noindent Steps 3 to 5 are \eq{eq:onemodel} with the formulas of Appendix~\ref{app:one}. The cost is one inversion of a $C\times C$ matrix. For the logistic loss and MLE, the replicon follows instead from the Hessian of the trained model, by \eq{eq:cos} for independent features of equal variance and by the expression in Appendix~\ref{n:cov} for correlated features.

\subsection{Probes of language models}
\emph{Texts.} Of the 19,488 comments with 4 to 50 words~\cite{borkan2019}, half have a toxicity of at least 0.5, and each of them has a counterpart of toxicity 0 with the same number of words. The 28,752 statements read ``The city of X is in Y.''\ for the cities of the GeoNames database~\cite{geonames} with more than 15,000 inhabitants and a name that occurs once. In about half of them the country is replaced by that of a randomly chosen city, so each country occurs about equally often in true and in false statements. The activations are averaged over the tokens of a comment, without the first token and up to the 64th, or taken at the final period of a statement. The probes use layer 3 of 6, 6 of 12 and 12 of 24 of the three Pythia models and layer 12 of 24 of Qwen2.5. Each coordinate of the activations is shifted and scaled to mean 0 and variance 1 over all texts. Each repetition has three disjoint training sets, copies of them with 1\% or 5\% of the texts replaced, and 2,000 further texts for the measurement.

\begin{figure}[!ht]
\centering\includegraphics[width=\textwidth]{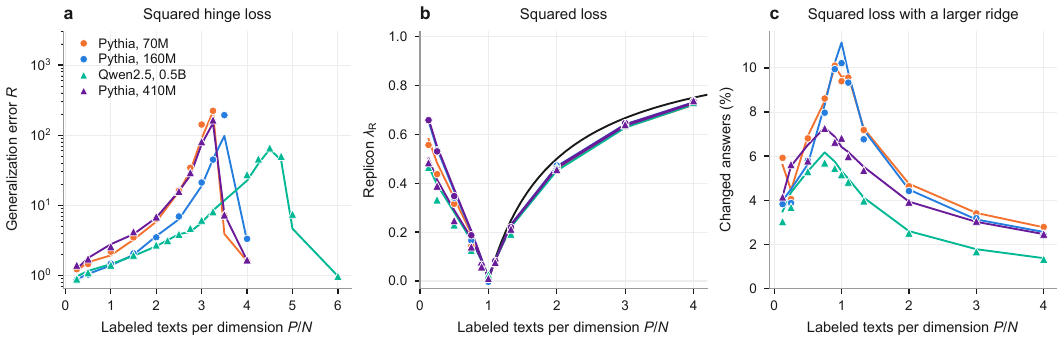}
\caption{\textbf{Further results for the probes of language models.} \panel{a}, GE of probes trained with the squared hinge loss at $\lambda=10^{-6}P$ versus the number of labeled texts. Symbols are medians over 12 repetitions, and lines are the prediction from one probe. \panel{b}, Replicon for the squared loss at $\lambda=10^{-6}P$. Symbols are the measurement $1-V/R$, colored lines are the prediction from one probe, and the black line is $1-N/P$. \panel{c}, Share of answers that change when 1\% of the training texts are replaced, for the squared loss at $\lambda=10^{-3}P$. Symbols and lines in \panel{b},\panel{c} are means over 12 repetitions. The dotted lines mark $P=N$. Circles belong to toxic comments and triangles to false statements.}
\label{fig:probes}
\end{figure}

\emph{Changed answers.} Let $\omega_\mu$ be, as above, the output for training text $\mu$ after removal of this text, multiplied by its label, and let $\bar h$ and $\sigma_h^2$ be its mean and variance over the training texts. On a new text the outputs of two probes, multiplied by the label, are taken as Gaussian variables with the mean $\bar h$ and the correlation $\cos\theta=1-\Delta/\sigma_h^2$, where $\Delta$ follows from \eq{eq:sqswap} and $V=(1-\lR)R$. Since the activations of different texts differ in length, the variance $\sigma_\mu^2$ of the output depends on the text. We take it proportional to the sum of the squared displacements of $\omega_\mu$ upon removal of one further training text, with the mean $\sigma_h^2$. Given $\omega_\mu$ for one probe, the probability that the other probe gives the opposite answer is, averaged over the training texts,
\begin{equation}
\frac1P\sum_\mu\Phi\bigg(\!-\mathrm{sign}(\omega_\mu)\,\frac{\omega_\mu\cos\theta+\bar h\,(1-\cos\theta)}{\sigma_\mu\sin\theta}\bigg),
\label{eq:flipfull}
\end{equation}
with $\Phi$ the normal distribution function. This is the prediction shown in Fig.~\ref{fig:predict}h. For small $s$ and equal $\sigma_\mu$ it becomes \eq{eq:flip}, according to which the share grows by the factor $\sqrt5=2.24$ when 5\% of the texts are replaced instead of 1\%. The measured factor is 2.13 to 2.37 for $P\ge2N$. At $P=N$, where the share saturates, it is 1.2 to 1.7.

\emph{All $P>N$ from one probe.} For Gaussian features and a vanishing ridge the weights of the squared loss, averaged over training sets, are those of the best linear predictor for every $P>N$. The mean $\bar h$ on new texts is then independent of $P$, the source is $S=1-\bar h$, and \eqs{eq:count}{eq:ge} give
\begin{equation}
R=\frac{(1-\bar h)P}{P-N},\qquad\sigma_h^2=R-(1-\bar h)^2=(1-\bar h)\Big(\bar h+\frac N{P-N}\Big).
\label{eq:onenumber}
\end{equation}
The share of correct answers is $\Phi(\bar h/\sigma_h)$, the known result for Fisher's linear classifier~\cite{raudys1998}, and \eq{eq:flip} holds with $\varrho=\exp[-\bar h^2/(2\sigma_h^2)]/(\sqrt{2\pi}\,\sigma_h)$. We take $\bar h$ from the outputs $\omega_\mu$ of one probe trained on $4N$ texts, so that no test data are needed. For each of eight such probes in the five cases of Fig.~\ref{fig:predict}g the share of correct answers agrees with the measured one to within 0.021 at all $P\ge1.1N$, and after averaging over the eight probes to within 0.009. With the averaged $\bar h$ the share of changed answers for 1\% of the texts is 0.94 to 1.16 times the measured one.

\emph{Length of the activations.} The unequal lengths lower the replicon below $1-N/P$ by up to 0.06 (Fig.~\ref{fig:probes}b). After all activations have been scaled to the same length, it equals $1-N/P$ to within 0.02 (Pythia with 70 and 160 million parameters).

\emph{Squared hinge loss and larger ridge.} With the squared hinge loss the GE peaks where the number of support vectors reaches the width of the model (Fig.~\ref{fig:predict}f). The threshold lies at $P\simeq3.1N$ to $4.6N$, depending on how well a linear classifier separates the two classes (Fig.~\ref{fig:probes}a). Near it the term of order $\Delta^{5/2}$ dominates (Appendix~\ref{n:swap}), and the separation of two probes that differ in 1\% of the texts is smaller than predicted by up to a factor of about 5. A ridge of $\lambda=10^{-3}P$ lowers the peak of the squared loss. The share of changed answers at $P=N$ is then 5 to 11\%, as predicted (Fig.~\ref{fig:probes}c).

\section{Fully connected networks}\label{n:net}
The replicon of a network follows from the variance as $1-V/R$ and from the response to replaced samples through \eq{eq:sqswap}. The law requires the two values to agree.

\subsection{Narrow networks}
In narrow networks the response is stronger than \eq{eq:sqswap} predicts, and the replicon obtained from it is close to zero over a range of sizes (Fig.~\ref{fig:net}b). The solutions of these networks do not form a convex set, since the training error rises on the straight line between two copies. With growing width this rise disappears, and the two values of the replicon approach each other (Fig.~\ref{fig:net}c).

In wide enough networks a curved path of low training error connects the copies even where the straight line does not. We searched for such paths among B\'ezier curves~\cite{garipov2018} with three free inner points, moved to lower the largest error along the curve. In the median over 12 pairs of copies the error rises by 0.02 to 0.04 on the best path up to $N=0.7P$ and by less than $10^{-3}$ from $N\simeq2P$ on. The solutions of these larger networks are thus connected but do not form a convex set, as in the perceptron with a negative margin and few samples per parameter~\cite{annesi2023}.

With 1\% instead of 5\% of the samples replaced, the replicon obtained from the response for digits is lower by a factor of 2 to 4 up to $N\simeq1.5P$, so the response there is not linear in $s$.

\subsection{Number of samples}
For digits and two hidden layers the ratio of the replicon obtained from the response to $1-V/R$ at $N\simeq46P$ is $1.09\pm0.11$, $0.89\pm0.05$ and $0.72\pm0.05$ for $P=100$, 200 and 400, so the size $N/P$ needed for \eq{eq:sqswap} grows with $P$.

\subsection{Replicon of wide networks}
The derivatives of the outputs of a network with respect to its weights play the role of its features. They are strongly correlated, which lowers the replicon. For the networks of Fig.~\ref{fig:net}b with $N\ge6P$, \eq{eq:count} gives 0.84 to 0.99, and $1-V/R$ is 0.39 to 0.48. The participation ratio~\cite{mel2021} of the kernel matrix $K$ at the trained weights (Appendix~\ref{app:networks}), which is the replicon of Gaussian features with the same correlations, is 0.18 to 0.34. The double removal of \eq{eq:onemodel} does not assume Gaussian features and agrees with $1-V/R$ to within 0.03.

\subsection{Step size}
Equation~\eqref{eq:law} describes how the end point of the training shifts with the data. Training with large steps can amplify a small change on its way, and the separation of two copies then stays finite for $s\to0$. For residual networks it is known that changing one weight by a single bit alters the trained model as much as training it from other initial weights, whereas linear models are unaffected~\cite{summers2021}. We therefore varied the step. It is given relative to the stability limit of gradient descent at the start of the training, $2(1+0.9)$ divided by the largest eigenvalue of $K$ (Appendix~\ref{app:networks}), where 0.9 is the momentum.

Networks with two hidden layers of 90 units ($N\simeq46P$) were trained with batches of five samples, a linear warm-up over 5 epochs and a cosine decay of the step over 200 epochs. As the step grows from 0.7\% to 6.6\% of the stability limit, half the step at which every training for digits diverges, the ratio of the two values of the replicon falls from $0.92\pm0.07$ to $0.35\pm0.03$ for digits, and from 0.7\% to 20\% it falls from $0.88\pm0.12$ to $0.53\pm0.04$ for clothing with ReLU units (Fig.~\ref{fig:net}d). At the smallest step one replaced sample out of 200 separates two copies by $0.010\,V$, where \eq{eq:sqswap} gives $0.009\,V$. At 6.6\% it separates them by $0.055\,V$. Without the noise of the batches the effect sets in at larger steps. With all samples in every step the ratio, averaged over 16 repetitions, is $0.88\pm0.05$ at 6.6\% of the limit and $0.85\pm0.05$ at 26\%, the steps used in Fig.~\ref{fig:net}a to c for $\tanh$ and for ReLU units. It falls to $0.41\pm0.04$ at 79\%, where two of the 16 repetitions diverged. For digits, reducing the step from 6.6\% to 1.6\% changes the GE by at most 5\% and the two values of the replicon by at most 0.02 (three widths).

\end{document}